\documentclass[fleqn,usenatbib]{mnras}

\usepackage{newtxtext,newtxmath}

\usepackage[T1]{fontenc}

\DeclareRobustCommand{\VAN}[3]{#2}
\let\VANthebibliography\thebibliography
\def\thebibliography{\DeclareRobustCommand{\VAN}[3]{##3}\VANthebibliography}

\usepackage{graphicx}	
\usepackage{amsmath}	
\usepackage{comment}
\usepackage{bm}
\usepackage{hyperref}

\newcommand{\HI}{H\,{\sc i}}
\newcommand{\HII}{H\,{\sc ii}}

\newcommand{\CI}{C\,{\sc i}}
\newcommand{\CII}{C\,{\sc ii}}
\newcommand{\OI}{O\,{\sc i}}

\newcommand{\DK}[1]{{\color[rgb]{0.0, 0.27, 0.13}DK: #1}}
\newcommand{\SB}[1]{{\color[rgb]{0.78,0.55,0.05}SB: #1}}

\newcommand{\ioffe}{Ioffe Institute, {Polyteknicheskaya 26}, 194021 Saint-Petersburg, Russia}

\title[\CII\, and HD emission]{Semi-analytical model for the \CII\ and HD far-IR emission from the galaxies}

\author[D.N. Kosenko \& S.A. Balashev]{
D.~N.~Kosenko,$^1$\thanks{E-mail: kosenkodn@yandex.ru},
S.~A.~Balashev,$^1$ \\
$^1$ \ioffe \\
}

\date{Accepted XXX. Received YYY; in original form ZZZ}

\pubyear{\the\year{}}

\begin{document}

\label{firstpage}
\pagerange{\pageref{firstpage}--\pageref{lastpage}}
\maketitle

\begin{abstract}
We present a semi-analytical model for the calculations of the \CII\ and HD far-IR line luminosity from the population of galaxies. Our model is built on the scaling relations that links halo mass with luminosity, radial profiles of metallicity, star-formation rate and other physical properties of the galaxies. A key novelty is the self-consistent treatment using semi-analytical formalism of the cold and warm neutral medium (CNM and WNM) phase separation, thermal balance, chemical abundances via H$_2$/\HI\ and HD/H$_2$ transition, and non-local thermodynamic equilibrium excitation of \CII\ and HD. 
Using the sampling from halo mass function we generate realistic galaxy populations and predict average \CII\ and HD emission of these galaxies. Our results reproduce observed \HI\ and H$_2$ column density distributions absorption line statistics from damped Ly$\alpha$ systems (DLAs), validating the phase separation prescription. We present predictions for the dependence of \CII\ and HD total luminosity as a function of halo mass, \CII\ luminosity function and power spectrum, including estimates of observational uncertainties for future line intensity mapping (LIM) experiments. Importantly, this work focuses exclusively on \CII\ and HD emission from the diffuse neutral medium, and we do not include contribution from photodissociation regions, which in some star‑forming galaxies may dominate the total \CII\ and HD 
luminosity. Consequently, our derived luminosities, especially for massive, vigorously star‑forming galaxies, should be considered as lower limits. However, the contribution of these galaxies can be reduced during the postprocessing of the obtained power spectrum of the LIM experiment by reducing the shot-noise component. 
\end{abstract}


\section{Introduction}
\label{sec:intro}

The interstellar medium (ISM) is a fundamental and widespread component of any galaxy. The ISM is separated into several phases, one of the most interesting of which is a cold diffuse phase or a cold neutral medium (CNM, $T\sim 100$ K, $n\sim 100$ cm$^{-3}$). Its main tracer is  molecular hydrogen, H$_2$, which strongly influences the physical and chemical state of the medium. However, H$_2$ has no dipole moment in the lower electronic state, and hence only recently started to be systematically assessable in emission using ro-vibrational transitions \citep{Padovani2022,Bialy2026}. Meanwhile, H$_2$ is mostly easily observed in absorption \citep[e.g.][and references therein]{Balashev2019,Krogager2020} using the permitted transition from Lyman and Werner bands. 

However, absorption line analysis has some limitations, one being a typically low volume filling factor of CNM and therefore low cross-section, i.e. small encounter probability \citep[][]{Noterdaeme2008, Balashev2018}. Another one is that absorption analysis inspects matter only along a line of sight. These problems can be overcome using the emission of other CNM tracers (e.g., HD, \CII, \CI, \OI), which traces the bulk of the medium. The evident limitation of emission line studies is that the emission from the main tracers of CNM is quite weak, and hence it can be applicable only once the desired sensitivity is reached, which is especially problematic for distant galaxies, due to cosmological dimming. Indeed, the modern instruments, such as ALMA, allow one to study line emission only from large and bright galaxies \citep[e.g. from \CII, ][]{Wang2024}, while it is well known that most galaxies in the Universe are relatively small and faint. A possible route to overcome these limitations is to collect emission from a large number of sources in the field of view of the telescope, so called Line Intensity Mapping (LIM) \citep[for review see][]{Kovetz2017}. This method allows to study emission from galaxies in a broad range of redshifts and takes into account the main population of galaxies. 

In this work, we discuss and describe line emission from two CNM species: hydrogen deuteride (HD) molecule and singly ionized carbon, \CII. HD molecule is an isotopologue of H$_2$, so its physical and chemical properties evidently different from H$_2$. 
The main process of HD formation is an ion-molecular reaction between D$^+$ and H$_2$, therefore HD predominantly exists in the medium, where H$_2$ abundance is high enough, while HD is also more sensitive than H$_2$ to UV photodissociation. Since both HD and H$_2$ are sensitive to physical conditions in the medium, the observed HD/H$_2$ abundance can provide the constraints on physical parameters in CNM \citep[e.g.][]{Kosenko2021, Kosenko2023}. Even more, as we showed in \citealt{Balashev2020}, the relative HD/H$_2$ abundance can be significantly enhanced in the low metallicity medium, due to higher ionization fraction of the medium, which in turn is pronouncedly relevant for the field galaxies in the remote Universe. The absorption line analysis of HD/H$_2$ molecules in DLAs and Magellanic Clouds confirm this effect \citep{Kosenko2021, Kosenko2023}. In turn, HD rotational transitions within the ground electronic state, relevant for emission line studies, are not so strictly forbidden as for H$_2$, and hence their spontaneous transitions are enhanced. This, from one side, increases the specific line emissivity, but from another side, makes HD rotational levels less populated, leaving, given typical temperatures and densities of diffuse ISM, $J = 1\to0$ (at 112 $\mu$m) as the dominant emission line from HD \citep{Khersonskii1977}. In spite of the technical limitations due to characteristic wavelength domain, this HD emission line has already been detected in our Galaxy \citep{Wright1999, Bergin2013}, but unfortunately no HD emission have been detected for distant galaxies to the date \citep[][]{Jones2020}. However possibility of observation of the Universe during cosmological Dark Ages, Cosmic Dawn and reionization using LIM technique have recently been proposed by \citealt{Breysse2022}.

Carbon first ionization potential is 11.25$\,$eV, so in the neutral ISM it exists predominantly in the singly ionized form.\footnote{Note that a fraction of the carbon can exist in the neutral form, \CI\,, depending on the physical conditions \citep{Balashev2024}, especially the number density, which correlates with presence of CNM and H$_2$ abundance. Since the fine-structure excitation of \CI\ are also enhanced at higher densities, the \CI\ line emission is supposed to be enhanced in CNM.} Since the first excited fine-structure level of $^2P_{1/2}$ is efficiently excited in the ISM, \CII\ line emission between the transition between fine-structure levels $^2P_{3/2} \rightarrow ^2P_{1/2}$ (157.7 $\mu$m line) has been widely studies as in Local Universe and at high redshifts \citep[e.g.][]{Pineda2014, Olsen2015, Croxall2017, Aravena2016, Wang2024}. Moreover \CII\, emission have already been proposed as a significant target for LIM experiments \citep[e.g.][and others]{Gong2012, Yue2015, Vallini2015}. The temperature and density dependence of the collisional excitation of $^2P_{3/2}$ level makes \CII\,157$\mu$m emission a dominant cooling process in the CNM \citep{Wolfire2003}. Moreover, it was recently shown, based on the absorption line measurements in DLAs, that the excitation of \CII\ (and hence \CII\ line emission) in CNM higher in comparison with WNM, and enhanced as metallicity decreases, due to dependence of the phase diagram on the latter \citep{Balashev2022}. Therefore, \CII\ line emission similarly to HD is supposed to be enhanced in the field galaxies in the remote Universe.   


In this paper, we present a model to calculate HD\,112$\mu$m and \CII\,157$\mu$m line emission from the galaxies using the semi-analytical approach \citep[based on][]{Krogager2019}. The major improvement is the detailed treatment of neutral medium phase separation, HD and \CII\ chemistry and excitation and its sensitivity to physical conditions \citep[i.e. metallicity][]{Balashev2020, Balashev2022}, instead of scaling relations, which are typically used for large cosmological simulations. We applied developed model and well measured statistical population properties of the galaxies for  calculation of the expected signal within LIM experiment. 
The paper is organized as follows. In Section~\ref{sec:gal} we provide detailed description on the modeling of the galaxies, profiles of main physical parameters, abundances of species and ISM structure and sampling of galaxy population in our model. 
In Section~\ref{sect:results} we apply our model to obtain of \HI\, and H$_2$ distribution functions, calculate HD and \CII\, emission of galaxies and make predictions for future LIM experiments. In Section~\ref{sect:discussion} we discuss the obtained results and some limitations of our model and in Section~\ref{sect:conclusions} we summarize our main results.

In this work we use standard flat $\Lambda$CDM model with $H_0 = 67.4$ km/(Mpc s), $\Omega_{\Lambda} = 0.68$ and $\Omega_{\rm m} = 0.32$ \citep[][]{Planck2020}.

\section{Simplistic model of the galaxy}
\label{sec:gal}

In this Section we present the model of the galaxies that was inspired by and constructed from the models of \citealt{Krogager2020,Krogager2020b} which are originally built on the model by \citealt{Fynbo2008}. However, we adjust the model to be anchored on the halo mass as the pivotal physical parameter that scales all other galactic parameters, e.g. galaxy luminosity, 
effective radius, etc. Additionally with in the model we propose the model to describe  CNM and WNM phase separation that allow us to calculate abundances of H$_2$ and HD using chemical semi-analytical calculations based on \citealt{Bialy2016, Balashev2020}, instead of using scaling relations \citep[see e.g.][]{Krogager2020}.

\subsection{Global parameters and profiles}
\label{sect:global_parameters}
We assumed that the galaxy properties are definitely described by a halo mass, which is supposed to be the main scaling parameter. 
Let us consider the dark matter halo with some mass, $M_{\rm h}$. The luminosity of the central galaxy, $L$, residing in the halo with mass $M_{\rm h}$ can be unambiguously defined using the halo mass approach 
using 
scaling between the halo mass and luminosity distributions:
\begin{equation}
\label{eqq:halo_mass_approach}
    \int_{M_{\rm h}} \frac{dn}{dM_{\rm h}'} dM'_{\rm h} = \int_{L} \varphi(L')dL'.
\end{equation}
Here, $dn/dM_{\rm h}$ is the halo mass function and $\varphi(L)$ is the luminosity function. In this work, we used the Sheth-Tormen halo mass function \citep{Sheth2001}, and the Schechter function for luminosity distribution \citep{Schechter1976}: 
\begin{equation}
    \varphi (L) = \varphi^{\ast}\left(\frac{L}{L^{\ast}}\right)^{\alpha}\exp\left(-\frac{L}{L^{\ast}}\right)
\end{equation}
The Schechter function is defined by three parameters: $L^{\ast}$ -- the characteristic luminosity, above which the luminosity distribution exponentially decays, $\alpha$ -- the slope of power-law dependence, and $\varphi^{\ast}$ -- the normalization factor. We used redshift (denoted by $z$) dependency of the values of these parameters \cite{Bouwens2015}: $M^{\ast}_{\rm UV} = -20.95 + 0.01\times(z - 6)$\footnote{to find $L^{\ast}$ one should use the standard relation $L_{\rm UV}[L_{\odot}] = 10^{0.4\times (4.83 - M_{\rm UV})}$. The typical value of $L^{\ast}$ at $z=0$ is $2\times10^{10}L_{\odot}$}, $\alpha = -1.87 - 0.10\times(z - 6)$, $\varphi^{\ast} = 0.47\times 10^{-0.27\times(z - 6) - 3}\,\rm Mpc^{-3}$. 

{  
We assume that the gas in galaxy is settled within a disk of the effective radius, that determines the exponential profiles of the main parameters
{  
\begin{equation}
    r_e = f_{\rm gas} r_{\rm vir},
\end{equation}
}

where $r_{\rm vir}$ is a virial radius of a galaxy with halo mass $M_{\rm h}$ calculated using formalism by \citealt{Bryan1998}:
\begin{equation}
r_{\rm vir} = \left(\frac{3 M_{\rm h}}{4\pi \Delta_c(z) \rho_{\rm crit}}\right)^{\frac13}, 
\end{equation}
where $\rho_{\rm crit}$ is a critical density of the Universe and $\Delta_c(z)$ is an overdensity scaled with cosmological parameters using standard parametrization from \citealt{Bryan1998}.
While some studies suggest that there may be additional power law dependence on $M_{\rm halo}$ and $(1+z)$ \citep{Padmanabhan2017, Somerville2018, Huang2017}, their values are found to be around 0, so for simplicity we did not consider such both dependencies. Normalization $f_{\rm gas}$ was taken as 0.06 to match column density distribution function obtained by \citealt{Noterdaeme2012}.

 We assumed that the disk has some thickness, $h_z$, which is important for the averaging of the random sightlines during the sampling. The aspect ratio, $h_z / r_e$, is provided by the following
\begin{equation}
\label{eq:q_0}
q_0 = 0.13 \left(\frac{M_{\rm h}}{M_{\rm h}^{\ast}}\right)^{-0.2} (1 + z)^{0.5}
\end{equation}
that describes that the disk become thicker for the low mass galaxies \citep{Roychowdhury2013} and at the higher redshift \citep{Lian2024}. The power law indexes of scaling with $M_{\rm h}$ and $(1+z)$ can be approximately derived assuming marginally stable Toomre disk $(Q\approx1)$, which gives
\begin{equation}
q_0 = \frac{h_z}{r_e} \approx \frac{\sigma_0(z)}{V_{\rm vir}},
\end{equation}
where virial velocity, $V_{\rm vir}$ can be defined from the  conservation of angular momentum during the spherical collapse
\begin{equation}
    V_{\rm vir} = \left(\frac{\Delta_c}{2}\right)^{\frac16} \left(G M_{\rm h} H(z)\right)^{\frac13}, 
\end{equation}
where $G$ is the gravitational constant, $H(z)$ is the Hubble constant, and observational data on the disk velocity dispersion $\sigma_0(z)$ as a function of redshift and halo mass is taken from \citealt{Wisnioski2015,Ubler2019}.
We also set a limiting maximum value for the aspect ratio, $q_0$ to be 0.6 \citep[see e.g.][]{Roychowdhury2013, SanchezJanssen2019} which is important at the low halo mass end.
}

The next important characteristics is metallicity profile, that we defined as
{  
\begin{equation}
\label{eq:z_prof}
    \log Z(r) = \log Z_{\rm median} + \gamma \left(\frac{r}{r_{\rm e}} - 1\right),
\end{equation}
 where $Z_{\rm median}$ is a metallicity at radius $r_{\rm e}$ given by mass-metallicity relation in the form presented by \cite{Ma2016}~\footnote{observations show that there should be metallicity floor at $\log Z \approx -3$. However, chosen scaling relations these values can be reached only for low mass galaxies, which have low SFR and gas mass and therefore do not contribute neither column densities, nor line luminosities.}:

\begin{equation}
    \label{eq:Z_median}
    \log Z_{\rm median} = 0.35\log \frac{M_{\rm star}}{10^{10}M_{\odot}} + 0.93e^{-0.43z} - 1.05,
\end{equation}
 where $M_{\rm star}$ is a stellar mass, connected with halo mass by stellar-to-halo mass relation \citep{Behroozi2019}.
}
Metallicity gradient $\gamma$ is also a function of redshift and stellar mass:
{  
\begin{equation}
\label{eq:gamma}
    \gamma = \gamma_0(1 + z)^{\mu},
\end{equation}
where we took $\mu = -0.4$, which
is consistent with the results, obtained by \cite{Curti2020b} and
\begin{equation}
\label{eq:gamma_0}
    \gamma_0 = -0.12 \left(\log M_{\star} - 7.8\right)
\end{equation}
which roughly reproduces observations by \cite{Belfiore2017}.
For dwarf galaxies ($\log M_{\star}\lesssim 7.8$) we assume flat profiles \citep[e.g.][]{Croxall2009}.
}

 We assumed that the dust abundance is scaled with metallicity, though the exact shape is not precisely defined observationally \cite[see e.g.][]{RemyRuyer2014}, we assumed a simple power-law dependence
\begin{equation}
    \label{eq:DTG}
    Z_d = Z_{d,\odot} \left(\frac{Z}{Z_\odot}\right)^{\alpha_{Z}},
\end{equation}
where $Z_{d,\odot} = 10^{-2}$ is the solar dust to gas ratio and $\alpha_Z=2$. We assumed that the spectral properties of the dust particles are the same as in MW, i.e. assuming the standard relation between the hydrogen column density and optical extinction, $A_{\rm V}$, as
\begin{equation}
    \label{eq:Av}
    A_{\rm V} = \frac{Z_d}{Z_{d,\odot}} \frac{N_{\rm H}}{N^{A_{\rm V}}_{\rm H}},
\end{equation}
$N^{A_{\rm V}}_{\rm H}=10^{21.3}\,\rm cm^{-2}\,\rm mag^{-1}$ is a scaling column density at solar metallicity. In our model, we assumed presence of carbon, oxygen, helium, hydrogen (in the form of H, H$_2$ and H$^+$) and HD molecules. 
The molecular abundances are described below, while the abundance of each considered metal 
follows the abundance pattern, taking into account the depletion into dust (for C and O) in the form of 
\begin{equation}
    \label{eq:abund}
    x_{\rm X} = n_{\rm X}^{\rm tot} / n = \left({\rm X / H}\right)_{\odot} Zd_{\rm X},
\end{equation}
\citep[where depletion $d_{\rm X}$ is taken from][]{Bialy2019}. Solar abundances of the elements are taken from \citealt{Asplund2009}, $n = n_{\rm H}^{\rm tot} \approx n_{\rm HI} + 2n_{\rm H_2}$ is a parameter in our model.

We assumed that the UV field in the galaxy is determined by combination of the UV from young stars (and hence proportional to the SFR) and the metagalactic background: 

{  
\begin{equation}
    \label{eq:UV}
    \frac{I_{\rm UV}}{\rm [Draine]} = \frac{\Sigma_{\rm SFR}(r)}{\Sigma_{\rm SFR, \odot}} + I_{\rm bg}.
\end{equation}
}

Here $\Sigma_{\rm SFR}$ is a surface star formation rate, with a value in the solar neighborhood ${\Sigma_{\rm SFR, \odot}} \approx 2.5\times 10^{-1}\, {\rm M_{\odot} yr^{-1} kpc^{-2}}$ \citep{Ostriker2010} and exponential decline

{  
\begin{equation}
\Sigma_{\rm SFR}(r) = \Sigma_{\rm SFR, 0}e^{-r / r_{\rm e}} = \frac{\rm SFR}{2\pi r_{\rm e}^2}e^{-r / r_{\rm e}},
\end{equation}
 where total SFR depends on the halo mass and redshift \citep[][eq. 15]{Popesso2023}. The background UV field $I_{\rm bg}$ depends on redshift and was found by integration of background UV intensity over $6-13.6$ eV \citep{Puchwein2019}.}
The cosmic ray ionization rate (primary hydrogen), $\zeta$, was assumed to be scaled linearly with SFR and hence with $I_{\rm UV}$ using following normalization
\begin{equation}
    \label{eq:crir}
    \zeta(r) = \zeta_0 \frac{I_{\rm UV}}{\rm  [Draine]},
\end{equation}
where we set $\zeta_0 = 10^{-16}$\,s$^{-1}$. 

The latter important global ingredient of the galaxy model is a total pressure profile, which is assumed to be
\begin{equation}
    \label{eq:p_tot_prof}
    P_{\rm tot}(r) = P_{\rm tot, 0} e^{ - \frac{2r}{r_e}} + P_{\rm fl},
\end{equation}
where $P_{\rm fl}$ is a pressure "floor" that we assume to exist as a representative pressure in  circumgalactic medium (CGM), that we assumed to be $10^2$\,K\,cm$^{-3}$ (which was not considered in the \citealt{Krogager2020} model) 
and $P_{\rm tot, 0}$ is the central pressure that is considered to be a function of the halo mass:
\begin{equation}
    \label{eq:p_tot_0}
    P_{\rm tot, 0} = P_{\rm tot, 0}^{\ast} \left(\frac{M_{\rm h}}{M_{\rm h}^{\ast}}\right)^{\frac{2}{3}}.
\end{equation}
 where $M_{\rm h}^{\ast}$ is mass of the halo where resides $L^{\ast}$ galaxy, obtained using Eq.~\ref{eqq:halo_mass_approach}.

\subsection{Thermal pressures}

In \citealt{Krogager2020b}, the authors used \citealt{Blitz2006} prescription, which allows them to derive the fraction of atomic and molecular hydrogen from pressure profiles, and consequently reproduce H$_2$ statistics measured in DLAs. However, while the latter dependence is well established in many galaxies, it is obtained empirically and based on the measurements of CO, as a tracer of the dense molecular gas. In turn, measurements in DLAs obtained directly using H$_2$ absorptions correspond to the diffuse medium, which dominates the cross-section of molecular gas. Additionally, for the purposes of this work, it is important to separate the warm and cold atomic phases, which is not addressed in \citealt{Blitz2006} since they are working with the total pressures, constrained from the stellar kinematics. Therefore, we propose another prescription to obtain the radial profiles of the three main phases\footnote{We will not consider the ionized gas, because the observables that we consider in this paper correspond to the neutral medium} and sampling the physical conditions, that are necessary for this work. We assumed that the thermal pressure, $P_{\rm th}$, is some fraction of the total pressure, sampled from log normal distribution, i.e. at each radius for $P_{\rm th}$ we have distribution 
\begin{equation}
    \label{eq:p_th}
    f_{P_{\rm th}}(P_{\rm th}) \propto \exp\left(-\frac{\log^2 \left(\frac{P_{\rm th}}{f_{p}P_{\rm tot}(r)}\right)}{2\sigma_p^2}\right)
\end{equation}
where the scaling factor $f_p$, and dispersion, $\sigma_p$, are adjustable parameters. We used $f_p =0.3$ as a fiducial value, indicating that the median $P_{\rm th}$ is a 0.3 of $P_{\rm tot}$, i.e. a kind of assuming of equipartition of the pressures between turbulent, magnetic and thermal ones. For dispersion we assumed $\sigma_p=0.3$, which correspond to the factor of two variation. In principle, specific value of the thermal pressure can be used to define the number density, temperature, and phase separation of the medium in the warm and cold phases. We can assess this using thermal equilibrium calculations. 

\subsection{Thermal equilibrium}
For each selected galaxy, specified by halo mass, at each radius, we used the values of physical parameters: metallicity, dust to gas ratio, UV field and cosmic ray ionization rate from radial profiles (see Section~\ref{sect:global_parameters}) to obtain the thermal equilibrium equation of state $n(T)$. 

The ISM temperature can be usually found by solving the equation of thermal balance:
\begin{equation}
    \label{eq:therm_balance}
    \Lambda(n, T) = G(n, T),
\end{equation}
where $\Lambda$ is a sum of cooling functions and $G$ is a sum of heating functions. 
Briefly, ISM is cooled mostly by line emission of \CII\, (157.7 $\mu$m), \CI\, (609 $\mu$m, 370 $\mu$m) and \OI\, (63 $\mu$m, 146 $\mu$m). 
We also took into account Ly$\alpha$ and electron recombination with dust grains and PAH cooling. All species and dust abundance were certainly scaled using Eqs~\eqref{eq:z_prof}, \eqref{eq:DTG}, and \eqref{eq:abund}.
Main heating processes in ISM are photoelectric heating and cosmic ray heating (through CR energy losses via ionization, dissociation etc). To simplify calculations, we do not take into account heating processes related to H$_2$ formation, UV pumping, and photodissociation. 
The cooling and heating functions have been taken from \citealt{Bialy2019}, except for line emission cooling which was calculated explicitly using the exact treatment of level excitation (similarly as it is described below for \CII\ in Section~\ref{sec:cii}).

\subsection{Phase separation}
The phase curve consists of two stable branches, warm, lasting up to $P_{\rm max}$ and cold, starting from $P_{\rm min}$, which are the functions of the metallicity, dust abundance, UV field and CRIR \citep[][]{Wolfire2003}, and hence are functions of the galactic radius. For reasonable ranges of physical parameters, $P_{\rm max} > P_{\rm min}$ and for the thermal pressures between $P_{\rm max}$ and $P_{\rm min}$, the warm and cold phases can coexist in pressure equilibrium. The filling factors of the warm and cold phases in real medium are likely defined by various processes, and may be tightly linked with complex hydrodynamics \citep[e.g.][]{Kannan2020, Deng2024}. For simplicity, we assumed that the filling factor of CNM, $f_{\rm CNM}$, which is a fraction of the medium (in terms of the column density) in CNM, to be 1 at $P_{\rm th} \gg P_{\rm max}$, 0 at $P_{\rm th} \ll P_{\rm min}$ and 0.5 in between, with some smoothing defined using sigmoid functions, formally
\begin{equation}
    \label{eq:f_cnm}
    f_{\rm CNM}(P_{\rm th}) = \frac{1}{2}\left(\frac{1}{1 + e^{-\frac{x-x_0}{\sigma_x}}} + \frac{1}{1 + e^{-\frac{x+x_0}{\sigma_x}}}\right), 
\end{equation}
where we used logarithmic scaling value $x = 2 \frac{\log(P_{\rm th}) - \log(P_{\rm min})}{\log(P_{\rm max}) - \log(P_{\rm min})} - 1$, $x_0=0.9$ and $\sigma_x=0.05$.
Evidently, the WNM filling factor is $f_{\rm WNM} = 1 - f_{\rm CNM}$. The phase curve and defined separation provide us with the sampling of the number density, $n$ and temperature, $T$, for each radius, which we will use in the following sections. We note that for each radius we have distributions of the aforementioned physical parameters.

\subsection{Hydrogen column density profiles}
\label{sect: HI_column_density}
The profile of the total hydrogen column density  is simply assumed to have exponential form:
\begin{equation}
    \label{eq:N_H}
    N_{\rm H}(r) = N_{\rm H, 0} e^{-\frac{r}{r_e}},
\end{equation}
where central value of $N_{\rm H}$ is taken as
\begin{equation}
    N_{\rm H, 0} = \frac{\Sigma_{\rm gas}}{\mu m_{\rm H}} = \frac{M_{\rm gas}(M_{\rm h})}{\mu m_{\rm H} \pi r_e^2}.
\end{equation}
Here $\mu = 1.36$ is a mean molecular weight and for mass of the cold gas in a galaxy is taken an approximation from \cite{Tacconi2018} for the simplicity. However other processes can be taken into account to obtain more precise function for the mass of gas, e.g. gas loss due to background UV radiation \citep{Okamoto2008} and observable break in masses of gas for dwarf galaxies \citep[e.g.][]{Bradford2018}.

The total hydrogen column density for the purposes of this paper is divided into three main phases: the warm atomic hydrogen, cold atomic hydrogen, and molecular hydrogen. The latter is reasonably assumed to be associated with only the cold phase, i.e. there is no H$_2$ in the warm phase. Thus, warm atomic hydrogen is simply taken as $N_{\rm HI, WNM} = N_{\rm H}(r) f_{\rm WNM}$. 
The hydrogen in CNM, $N_{\rm H, CNM} (r) = N_{\rm H}(r) f_{\rm CNM}$ at each galactic radius was split into atomic and molecular by a slightly modified prescription of \HI/H$_2$ transition from \citealt{Bialy2019}, where we solved 
\begin{equation}
    \label{eq:HIH2}
    N_{\rm H, CNM}(r) (1 - f_{\rm HI, add}) = N_{\rm HI}(N_{\rm H_2}) + 2 N_{\rm H_2}, 
\end{equation}
to get the values of $N_{\rm H_2}$, where the $N_{\rm HI}(N_{\rm H_2})$ is a function defined by \citealt{Bialy2016} model 
which also used $Z_d$, $I_{\rm UV}$, $\zeta$ and number density as external parameters. 
Since the latter depends on the thermal pressure, which we sampled for each radius, we calculated the distributions of $N_{\rm H_2}(r)$. Evidently, the atomic hydrogen column density in CNM can be found as $N_{\rm HI} = N_{\rm H} f_{\rm CNM} - 2 N_{\rm H_2}$. An extra additive $f_{\rm HI, add}$, describes the presence of atomic hydrogen, either in the self-shielded parts of the H$_2$ medium from cosmic ray dissociation, or as a result of the hydrodynamical/geometrical/radiative transfer effects. Indeed, the prescription we used is written for the plane-parallel geometry, while the H$_2$ shielding occurs in the permitted transitions, and hence is very sensitive to exact geometry and kinematics of the medium (which is defined by complex hydrodynamical processes). An additional argument for using this additive fraction is a possibly multilayer structure of the HI/H$_2$ transition and, hence, is also tied up with the hydrodynamics of ISM. More specifically, once we calculated the values of the column densities integrated over the radius, one can assume it as a fraction of the non shielded medium for the random line of sight over the specific radius. This is well in line with resolved observations of \HI\ in the local galaxies, which, while confirms the deficit of \HI\ towards the galaxy center, still indicates some reasonable fraction of the \HI\ gas \citep{Gratier2010,Zabel2022}. 

\begin{figure*}
    \begin{minipage}{0.49\textwidth}
        \includegraphics[width=\linewidth]{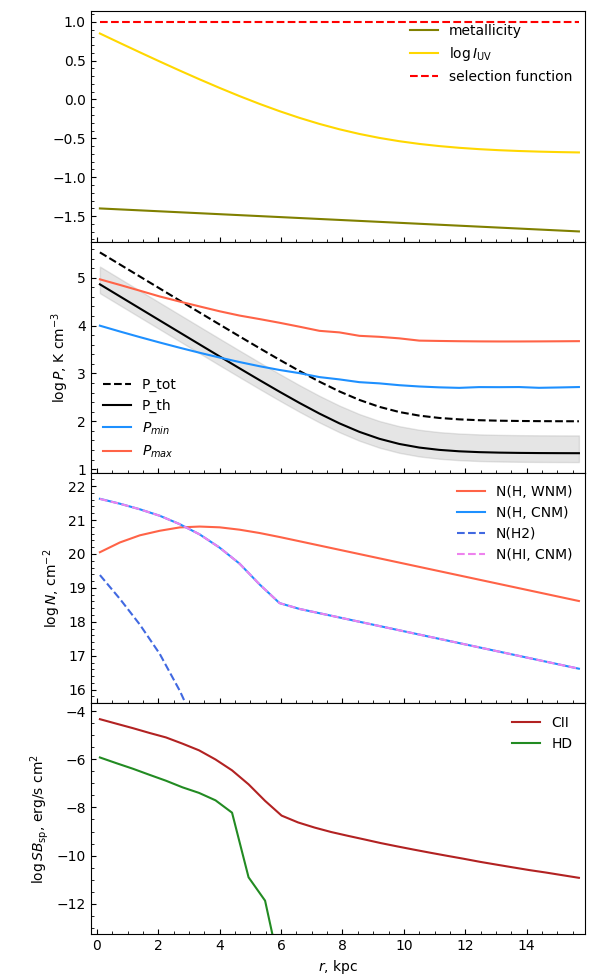}
    \end{minipage}
    \hfill
    \begin{minipage}{0.49\textwidth}
    \includegraphics[width=1\linewidth, ]{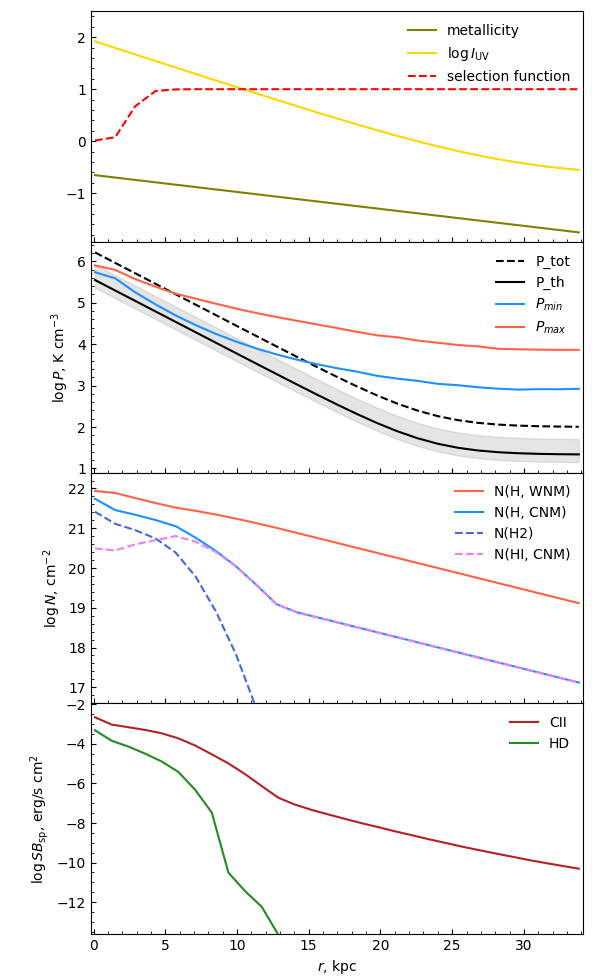}
    \end{minipage}
    \caption{The profiles of the global parameters, physical conditions and column densities of the galaxy resides in halo with masses $M=10^{11}\,M_{\odot}$ ({\it left}) and $M=10^{12}\,M_{\odot}$ ({\it right}). The top panel shows the metallicity (olive), UV field (orange, scaled with SFR) and selection function (red) profiles. The second panel present the pressure profiles: the black solid line and gray band indicate the thermal pressure median value and 90 percentile central interval, that is scaled from the total pressure, shown by black dashed line. The red and blue dashed lines, indicate the $P_{\rm max}$ and $P_{\rm min}$, respectively -- the pressures boundaries, at which warm and cold phases can be coexisted in the pressure equilibrium. The third panel indicate the column densities profiles of the hydrogen in different phases, the blue and red solid lines show the splitting into cold and warm phases, respectively, while the dashed violet and blue lines indicate the splitting of the cold phase into atomic and molecular hydrogen, respectively. The bottom panel show profiles of \CII\, (red) and HD (green) surface brightness. Note, that we show here only the mathematical expectations of these values (see Eq.~\eqref{eq:sampling}), while during calculation we have the distribution of these quantities at each radius, see text for details.}
    \label{fig:prof}
\end{figure*}

In Figs.~\ref{fig:prof} we plot examples of radial profiles of the mentioned quantities for the galaxy residing in the halo with $M_{\rm h}=10^{11} M_{\odot}$ and $10^{12} M_{\odot}$. 
The top panel present the profiles of the global parameters and visibility function due to dust extinction, which is taken similarly as in \citealt{Krogager2020}
\begin{equation}
    \label{eq:sel}
    V_{\rm sel}(A_{\rm V}) = \frac{1}{\cosh\left(\left(\frac{A_{\rm V}}{A_{\rm V, \rm crit}}\right)^ 2\right) },
\end{equation}
where $A_{V, \rm crit} = 0.25$. 
Since by construction, at each radius, we assumed the distribution of $P_{\rm th}$, we have a distribution of most of the other quantities, as $f_{\rm CNM}$, $f_{\rm WNM}$, $n$, $T$, $N_{\rm HI}$, $N_{\rm H_2}$. In third panel of Fig.~\ref{fig:prof} we plot the radial profiles of the column densities, of the \HI\ and H$_2$ in different phases, as the mathematical expectation of the values calculated over the thermal pressure distribution, i.e.
\begin{equation}
    \label{eq:sampling}
    x = \int x(P_{\rm th}, ...) f_{P_{\rm th}} (P_{\rm th}) dP_{\rm th}
\end{equation}

Using profile distributions of the physical parameters and hydrogen column densities we can obtain the abundances of \CII\ and HD.

The main parameters of the galaxy model  described above, their description and fiducial quantities are provided in Table~\ref{tab:parameters}. 
\begingroup 
    \setlength{\tabcolsep}{10pt} 
    \renewcommand{\arraystretch}{1.5} 
    \begin{table*}
        \centering
        \caption{Parameters of the galactic model}
        \begin{tabular}{ l l l c}  
        \hline 
            Parameter & Fiducial model & Description & Reference \\
            \hline \hline   
            \multicolumn{4}{c}{{ Model parameters}} \\
             \hline
            $z$ &  & The redshift of the galaxy & \\
            $M_{\rm h}$ &  & Mass of dark matter halo of galaxy & \\
            $M^{\ast}_{\rm UV}$ & $-20.95 + 0.01\times(z - 6)$ & UV magnitude of the galaxy at turnover of the Schechter function & \citealt{Bouwens2015} \\
            $L^{\ast}$ & $10^{0.4\times (4.83 - M_{\rm UV})}L_{\odot}$ & The luminosity of galaxy with $M^{\ast}_{\rm UV}$ & \\
            $\alpha$ & $-1.87 - 0.10\times(z - 6)$ & The slope of the luminosity function & \citealt{Bouwens2015} \\
            $\varphi^{\ast}$ & $0.47\times 10^{-0.27\times(z - 6) - 3}$ & The normalization of luminosity function & \citealt{Bouwens2015} \\
            $f_{\rm gas}$ & 0.06 & Normalization for effective radius & this work \\ 
            $Z_{d,\odot}$ & $10^{-2}$ & DTG mass ratio at solar metallicity & \citealt{RemyRuyer2014}\\
            $\alpha_{Z}$ & 2 & The power-law index of metallicity-DTG ratio & this work\\
            $N^{A_{\rm V}}_{\rm H}$ & $10^{21.3}\,\rm cm^{-2}\,\rm mag^{-1}$ & $A_{\rm V}-N_{\rm H}$ scaling at solar metallicity & \citealt{Savage1979}\\
            $P_{\rm fl}$ & $10^2$\,K\,cm$^{-3}$ & Asymptotical pressure in CGM & this work\\
            $P_{\rm tot, 0}^{\ast}$ & {   $4\times 10^6$\,K\,cm$^{-3}$} & central pressure of $L^{\ast}$ galaxy & \citealt{Krogager2020b}\\
            $f_{P_{\rm th}}$ & log-normal & Distribution of $P_{\rm th}$ calculated at each radius & this work \\ 
            $f_{p}$ & $0.3$ & Scaling factor of $P_{\rm th}$ relative to $P_{\rm tot}$ in $f_{P_{\rm th}}$ distribution  & this work\\
            $\sigma_{p}$ & $0.3$ & Dispersion of $f_{P_{\rm th}}$ distribution  & this work\\
            $A_{V, \rm crit}$ & $0.25$ & The scaling parameter of the selection function  &  \citealt{Krogager2020b}\\
            \hline
             \multicolumn{4}{c}{{Scaling relations}} \\
             \hline
             {   $q_0$} &  & {Thickness to effective radius ratio } & {  Equation~\ref{eq:q_0}} \\ 
              {   $Z(r)$} & & {  Metallicity profile} & {  Equation~\ref{eq:z_prof}} \\ 
              {   $Z_{\rm median}$} & & {  Metallicity at radius $r_e$} & {  Equation~\ref{eq:Z_median}} \\
            {   $\gamma$} &  & {  Metallicity gradient} & {  {  Equations~\ref{eq:gamma}, \ref{eq:gamma_0}}} \\
            {   $I_{\rm UV}(r)$} & & {  UV field intensity profile} & {  Equation~\ref{eq:UV}} \\ 
            {  SFR} &  & {  Star formation rate } & {  \cite{Popesso2023}}  \\ 
            {   $I_{\rm bg}$} &  & {  Background metagalactic UV field} & {  \cite{Puchwein2019}} \\
            {   $M_{\star}$} & & {  Stellar mass, scaled with {   $M_{\rm halo}$}} & {  \cite{Behroozi2019}} \\
            {   $M_{\rm gas}$} &  & {  Mass of the cold gas, scaled with {   $M_{\rm halo}$}} & {  \cite{Tacconi2018}} \\
            
            \hline \hline  
        \end{tabular}  
        \label{tab:parameters}
    \end{table*}
\endgroup

\subsection{\CII\ abundance and excitation}
\label{sec:cii}

To get \CII\, abundance we used balance equation between formation and destruction processes of \CII. \CII\, mostly forms via ionization of \CI\, (we took into account ionization by UV radiation and cosmic rays) and is destroyed by recombination (here we assumed radiative recombination and recombination on the dust grain surface):
\begin{equation}
    I_{\rm UV} D_0^{\rm C}n_{\rm CI} + k_{\zeta}^{\rm C}n_{\rm CI} = \alpha_{\rm rr}^{\rm C}n_{\rm e}n_{\rm CII} + \alpha_{\rm gr}^{\rm C}nn_{\rm CII}.
\end{equation}
To solve this equation we used 
\begin{equation}
    n_{\rm CI} + n_{\rm CII} = n_{\rm C}^{\rm tot} = n\left({\rm C/H}\right)_{\odot}Z,
\end{equation}
i.e. in the cold diffuse medium most of carbon exist in the \CII\, and some fraction of neutral form, while the fraction of carbon in the form of molecules is negligible. We also assumed $n_{\rm e} = n_{\rm HII} + n_{\rm CII}$ \citep[for details of \HII\, abundance calculations see e.g.][]{Balashev2020}.


To find number density on $^2P_{3/2}$ excited level, $n_{\rm CII}(^2P_{3/2})$, 
that is needed to {  obtain} the \CII\,157$\mu$m line luminosity, we used standard detailed balance calculations \citep{Balashev2022}. We used excitation by collisions with H, H$_2$ (ortho- and para- separately, with the ratio defined by the kinetic temperature), H$^+$, and $e$, and pumping by CMB (as it can become important for \CII\, at high redshifts) and explicitly take into account the actual number densities and temperatures. The collisional coefficients were taken from \citealt{Barinovs2005, Foster1996, Klos2020, Wilson2002}.
\CII\, excitation is calculated self-consistently with thermal balance, as \CII\ is one of the main coolant of the neutral gas and its excitation crucially depends on temperature. 

\subsection{HD model}
The abundance of HD molecule depends on the self-shielding in the medium and hence is a complex function of the physical parameters and column densities. For HD we used the simple formalism presented in \citealt{Balashev2020} to calculate the relative abundance of HD that is based on the \HI/H$_2$ transition used in the previous section. Within this formalism, $N_{\rm HD}$ is a function of $n$, $I_{\rm UV}$, $Z$, CRIR and H$_2$ column density.
More specifically, the number density of HD molecules in the medium can be found from 
\begin{equation}
    n_{\rm HD} = \frac{\rm D}{\rm H}n\frac{\beta_{\rm chem}f_{\rm H_2} + \beta_{\rm dust}}{1 + \beta_{\rm chem}f_{\rm H_2} + \beta_{\rm dust}}.
\end{equation}
Here $\beta_{\rm chem}$ and $\beta_{\rm dust}$ are combinations of physical parameters, H$_2$ column density and HD self-shielding function \citep[see equations 8 and 9 in ][]{Balashev2020}.

We determine the excitation of the HD rotational levels using a similar excitation model as for \CII, but assuming first three  
rotational levels. We assumed that collisional excitations dominate the level population, i.e. we neglected UV pumping, which is important only for unshielded, external regions of the cloud, while the line emission is mostly determined by the bulk of the cloud, since the lines are optically thin. For calculations of the collisional coefficients we used the data from the Meudon PDR code.

\subsection{Sampling the galaxy population}
\label{sec:sampling}
Since we used the halo mass as a pivotal galaxy parameter, it is quite natural to sample the galaxy population using the halo mass function, $f_M(M_{\rm h}, z) = dn/dM_{\rm h}$, which is well established to have redshift evolution. This function is constrained by both observations and numerical modeling (while adjusted to a combination of the observational quantities). In this work we used an approximation by \citealt{Sheth2001} to obtain a sample of galaxies with halo masses in the range [$10^{10}$, $10^{15}$]\,$M_{\odot}$. As noted above, the halo mass function and the galactic properties depend on the redshift. 

\section{Results}
\label{sect:results}

\subsection{Matching with absorption line statistics}
\label{sec:match_abs}
\begin{figure}
    \centering
    \includegraphics[width=1\linewidth]{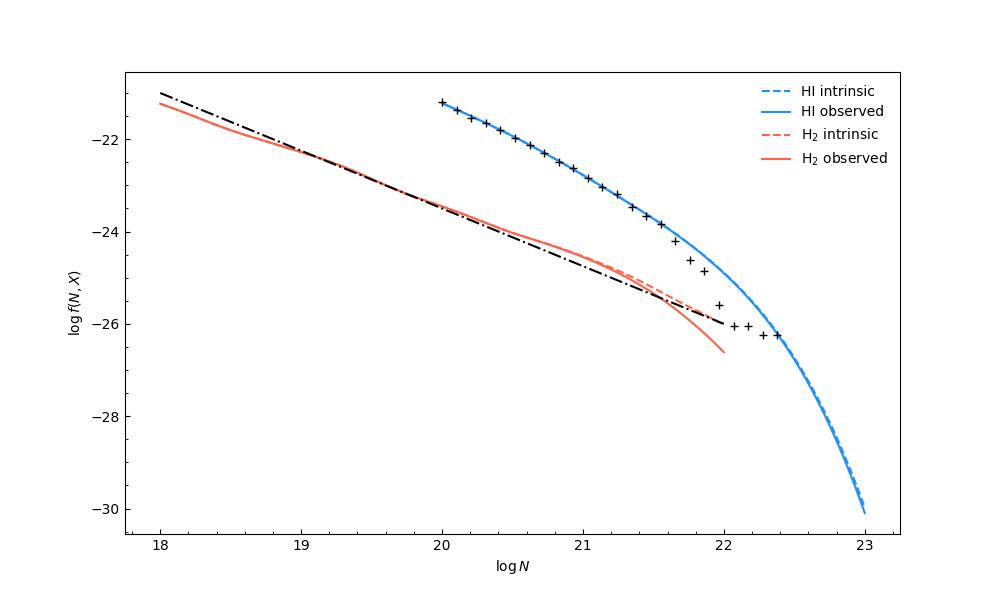}
    \caption{Predicted \HI\, (blue) and H$_2$ (red) distribution functions at $z = 3$. Here dashed curves show distribution functions from sampled values of $N({\rm HI})$ and $N({\rm H_2})$, solid curves ``observed'' distribution functions. 
    Black dashed-dotted line is the H$_2$ distribution function obtained by \citealt{Balashev2018} and black crosses show \HI\, distribution function obtained by \citealt{Noterdaeme2012}. 
    }
    \label{fig:HI_H2_statistics}
\end{figure}
Previously, \citealt{Krogager2020, Krogager2020b} show that sampling of {  their} simplistic galaxy model well {  reproduces} absorption line statistics, such as metallicity, impact parameter, 
\HI\, and H$_2$ column density distributions. 
Since our model is different with \citealt{Krogager2020b} {  not only} in the part of the neutral phases and \HI/H$_2$ separation, {  but also exploits other approximations e.g. for effective radius, metallicity and UV field intensity profiles,}
it is reasonable to discuss if we can reproduce \HI\, and H$_2$ column density distributions with our {  modifications}. 

To do this we sampled galaxy population, as was described above in Section~\ref{sec:sampling}. In each galaxy we find random position with probability $P(b)\propto b$ (where $b$ is an impact parameter, i.e. distance to the galaxy center). At this position we calculate physical parameters ($Z(b)$, $\zeta(b)$, $I_{\rm UV}(b)$, $P_{\rm tot}(b)$), to find distribution of \HI\, and H$_2$ column densities in this position (see Sections~\ref{sect:global_parameters} and \ref{sect: HI_column_density}). {  We also took into account orientation of the disk and its thickness, in the form of $N / \sqrt{u^2 + q_0^2(1 + u^2)}$, where $u = \cos i$, $i$ is a disk inclination, which we assumed to be uniformly random and $q_0$ scales thickness of the disk (see Section~\ref{sec:gal}),
since we found that is crucial  for reconstruction of the observed distribution functions.}
Additional details to the column density distribution sampling are provided in the Appendix~\ref{sec:col_den_distr}.
Distribution functions, obtained  within our model framework are shown in the Fig.~\ref{fig:HI_H2_statistics}. 
We show for the comparison \HI\, and H$_2$ distribution functions obtained from analysis of Damped Ly$\alpha$ (DLA) systems in quasar spectra at high redshifts \citep[][]{Noterdaeme2012, Balashev2018}. In our model we sample impact parameters up to $7r_e$, as was noted above, so we do not take into account halo of galaxies, which causes a difference with the observed distribution functions. Also in our model dominate low-massive galaxies, as we sample from halo mass function. 



\subsection{Line emission}
\label{sec:emission}

\begin{figure}
    \centering
    \includegraphics[width=\linewidth]{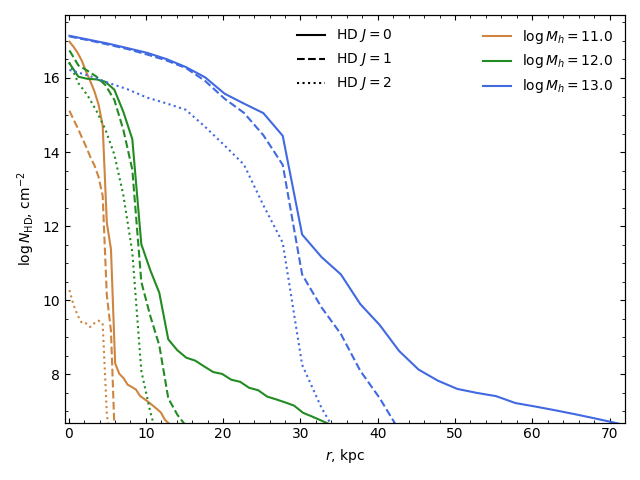}
        \caption{Radial profiles of HD column densities at three lower rotational levels for halo masses $10^{11}$, $10^{12}$, $10^{13}$ $M_{\odot}$ (orange, green and blue curves, respectively) at redshift $z = 3$. Here solid curves show abundance of HD $J = 0$, dashed curves show HD $J = 1$ and dotted curves show HD $J = 2$. 
        }
    \label{fig:N_HD_profile}
\end{figure}

For convenience, as we operate above with the column densities, we used the surface brightness as a quantity to describe specific line luminosities. Since considered \CII\ and HD lines are optically thin, at the certain radius and for the certain sampled realization of $P_{\rm th}$ surface brightness of the lines can be given as 
\begin{equation}
    \label{eq:sb}
    {\rm SB}_{\rm sp} = N_{\rm sp,u}(r, P_{\rm th}) A_{\rm ul} E_{\rm ul},
\end{equation}
Here $A_{\rm ul}$ and $E_{\rm ul}$ are the Einstein coefficient of the spontaneous transition and energy difference between the upper and lower levels, respectively, and $N_{\rm sp, u}$ is column density of the upper level of species. To get column density, we integrate number density $n_{\rm sp, u}$ over line of sight:
\begin{equation}
    N_{\rm sp, u} = \int n_{\rm sp, u}dl = \int \frac{n_{\rm sp, u}}{n_{\rm H}} dN_{\rm H}.
\end{equation}
Examples of column density profiles for HD $J = 0, 1$ and $J = 2$ for different halo masses are shown in the Fig.~\ref{fig:N_HD_profile}.

\begin{figure*}
    \begin{minipage}{0.49\textwidth}
        \includegraphics[width=\textwidth]{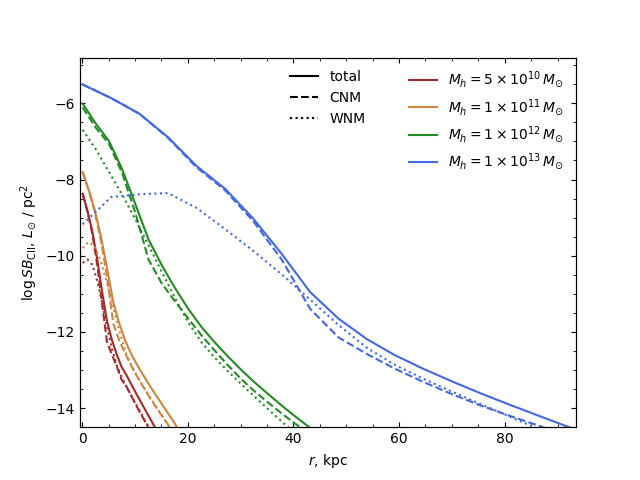}
    \end{minipage}
    \hfill 
    \begin{minipage}{0.49\textwidth}
        \includegraphics[width=\textwidth]{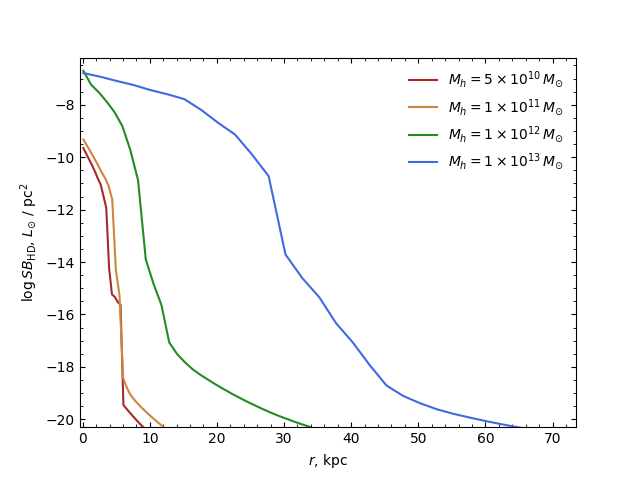}
    \end{minipage}
    \caption{Radial surface brightness profiles for \CII\, ({\it left panel}) and HD ({\it right panel}) emission. Profiles are calculated for halo masses $5\times 10^{10}$, $10^{11}$, $10^{12}$ and $10^{13}$ $M_{\odot}$ (red, orange, green and blue respectively) at redshift $z = 3$. Dashed curves on the left panel show contribution from only CNM {  and dotted curves show contribution from WNM}.
    }
    \label{fig:SB_profiles}
\end{figure*}

In Fig.~\ref{fig:SB_profiles} we compare the calculated luminosity profiles of the \CII\ and HD lines, for the galaxies reside in the halos of various masses. In this paper, we focus on the emission from CNM, but note that \CII\, can also be excited in WNM. However contribution from WNM is quite low in comparison with CNM (on the left panel we show 
{  fractions of emission from CNM and WNM by dashed and dotted curves, respectively}). 

\begin{figure*}
\begin{minipage}{0.49\textwidth}
\centering
\includegraphics[width=\textwidth]{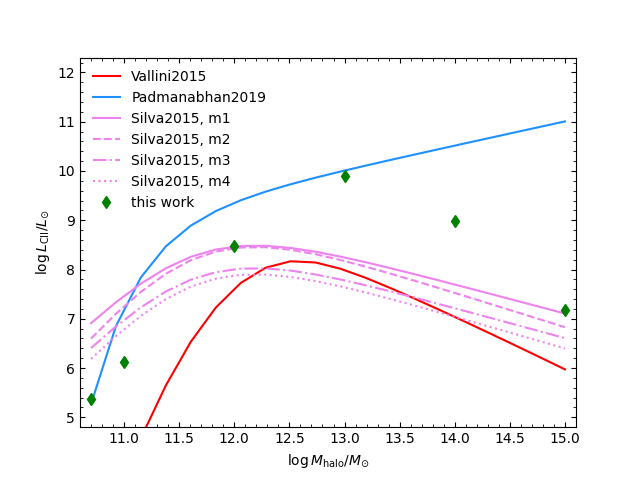}
\end{minipage}
\hfill
\begin{minipage}{0.49\textwidth}
\centering
\includegraphics[width=0.99\textwidth]{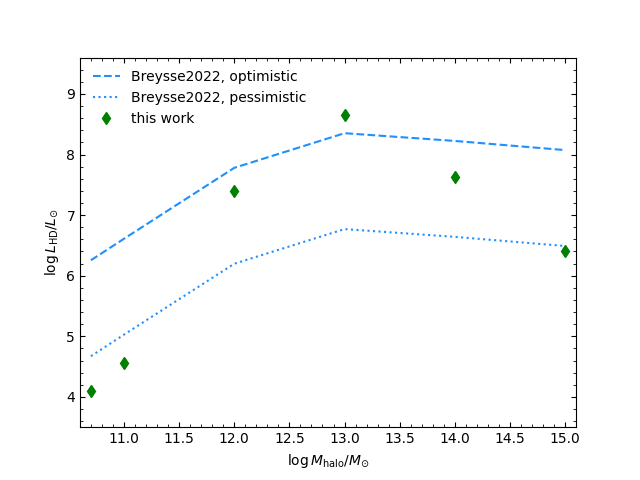}
\end{minipage}
\caption{\CII\, (on the left panel) and HD (on the right panel) 
total line luminosities as function of total galaxy luminosity. 
Results, obtained for \CII\, line luminosity are compared with function derived by \citealt{Vallini2015} (red), \citealt{Silva2015} (pink) and \citealt{Padmanabhan2019} (blue), our results are shown by green diamonds. {  We compare obtained HD line luminosity with the results of model \citealt{Breysse2022}, where their optimistic model is shown by dashed curve and pessimistic is shown by dotted curve.}
Luminosities are calculated for galaxies at $z=3$. 
}
\label{fig:total_luminosity}
\end{figure*}

The total line luminosity of the galaxy is 
\begin{equation}
    L^{\rm tot}_{\rm sp} = \int\limits_{0}^{r_{\rm up}}4\pi rdr \int {\rm SB}_{\rm sp}(r) f_{P_{\rm th}}(r) dP_{\rm th},
\end{equation}
where integration should be obtained up to some reasonable limit, i.e. several effective radius, $r_{\rm up} = 7 r_e$. Total \CII\, and HD luminosities as functions of halo mass are shown in the Fig.~\ref{fig:total_luminosity}, we compare calculated \CII\, total luminosity with approximations obtained earlier \citep{Vallini2015, Silva2015, Padmanabhan2019}. 
{  HD luminosity as a function of halo mass is compared with the calculations of the model proposed by \citealt{Breysse2022}, where we used their Eq.~10 and the total molecular mass estimate scaled from stellar mass as a function of halo mass. Relative to their value HD luminosity is strongly peaking for $M_{\rm halo} \gtrsim 10^{13} M_{\odot}$, but overall is found in between \cite{Breysse2022} results calculated for their optimistic and pessimistic models with $T = 50$ and $20$\,K, respectively. The main driver of the difference is that we did not assumed fixed temperature (i.e. fixed population of HD levels) and ${\rm HD}/{\rm H_2}$ ratio (set to be $10^{-4}$) as in \citealt{Breysse2022} model. Instead, we calculated the population of HD levels (from the thermal balance) and HD/H$_2$ abundances explicitly. The latter is important since $N_{\rm HD}$ can be enhanced in diffuse gas, especially at low metallicities \citep{Balashev2020}. However, we also note that our prescription consider only diffuse molecular gas, while for scaling from \citealt{Breysse2022} we used an estimate of the total molecular gas. 
}

\subsection{Intensity mapping}
\label{sec:im}

As we show in the previous sections the \CII\ and HD luminosities are relatively low, and at the present moment accessible only for \CII\ only for the most massive galaxies. However, since the galaxy sampling well reproduces absorption line statistics, i.e. the model is relevant for the galaxy population across the mass/luminosity distribution, we can use the described formalism for the intensity mapping experiments. This includes both predictions and analysis of the observation, which have begun to emerge. Such a semi-analytical model has prominent advantage for the intensity mapping -- it's calculation are fast and versatilely, since it is not reliable on the heavy-weighted cosmological (hydrodynamical) simulations, and parameters of the model can be easily fine-tuned. In that section, we discuss the application of the proposed model for intensity mapping experiments.

We assumed that the lines are optically thin, which is likely the case for HD\,112$\mu$m, but may not be the case for \CII\,157$\mu$m. In that assumption, we did not consider the sampling of the galaxies over orientation angles.

\subsection{\CII\, luminosity function}
\begin{figure}
    \centering
    \includegraphics[width=1\linewidth]{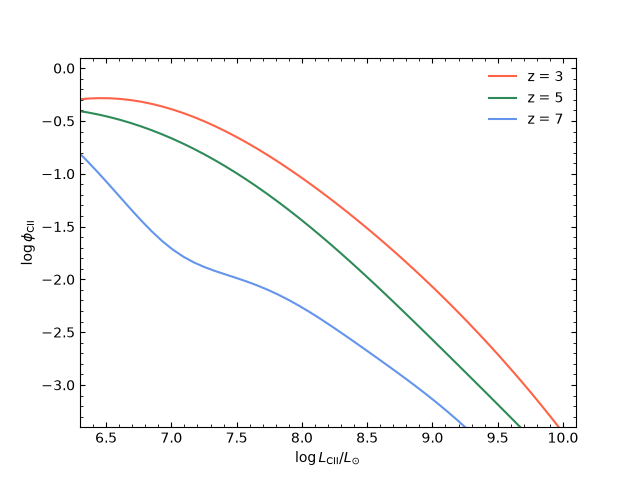}
    \caption{\CII\, luminosity function for redshifts $z = 3$ (red), $z = 5$ (green) and $z = 7$ (blue).}
    \label{fig:CII_distr_function}
\end{figure}

One of the aims of the LIM measurements is to constrain \CII\, luminosity function. To the date it is highly uncertain, especially at faint end, due to observational limitations \citep[e.g.][]{Yan2020, Loiacono2021}. We sample galaxies from halo mass function which takes into account the main population of galaxies, therefore
our model allows to predict \CII\, luminosity function. Unlike previous works \citep[e.g.][]{Lagache2018, Marcuzzo2025} we directly sample galaxies in the same way as described in the Section~\ref{sec:sampling} and calculate \CII\, emission for each galaxy using thermal balance and excitation calculations. Our prediction of \CII\, luminosity functions for galaxies at $z = 3$, 5, 7 are shown in Fig.~\ref{fig:CII_distr_function}.

\subsection{Average intensity}

The intensity of the radiation from one galaxy is
\begin{equation}
    I_1 = \frac{L_{\rm sp}}{4\pi D_L^2 \delta\nu \Omega},
\end{equation}
where $L_{\rm sp}$ is a total line luminosity (here \CII\, or HD), $D_L$ is a luminosity distance, $\delta\nu$  is a frequency bandwidth, used in observations, $\Omega$ is angular size of observed pixel. The two later quantities are defined by the instrument.
For defined band centered at $\nu_0$ and bandwidth $\delta\nu$ there can be found large number of galaxies at corresponding redshifts, $z$:
\begin{equation}
\frac{\nu_{\rm rest}}{\nu_0 + \delta\nu/2} - 1\leq z\leq \frac{\nu_{\rm rest}}{\nu_0 - \delta\nu/2} - 1.
\end{equation}

Therefore total measured intensity in a given pixel of size $\Omega$ in frequency bin $\delta\nu$ is
\begin{equation}
I_{\rm sp} = \frac{1}{\Omega\delta\nu}\sum_j \frac{L_{\rm sp}^j}{4\pi D_{L, j}^2}.
\end{equation}
Here $D_{L, j}$ depends on the redshift of a galaxy $j$, $z_j$, line emission of galaxy $L_{\rm sp}^j$ is calculated in Section~\ref{sec:emission}.


Replacing summing by integration, one can obtain average intensity at redshift $z$ \citep[see e.g.][]{Oxholm2022} 
\begin{equation}
\label{eq:mean_intensity}
    I_{\rm mean} = \frac{\lambda_{\rm rest}}{4\pi H(z)}\int dM_{\rm h}\frac{dn}{dM_{\rm h}} L_{\rm sp}(M_{\rm h}, z),
\end{equation}
where $H(z)$ is Hubble parameter, $\lambda_{\rm rest}$ is a rest-frame wavelength at which species emits. 

\subsection{Power spectrum}
\label{sec:ps}

The power spectrum is a useful tool to work with weak intensity mapping signals under the influence of strong contamination. In the minimal assumptions, the power spectrum of the derived intensities consists of clustering and shot noise components \citep[e.g.][]{Kovetz2017}:
\begin{equation}
    P = P_{\rm clust} + P_{\rm shot},
\end{equation}
where shot noise component is a second moment of line luminosity function and accounts for discrete nature of galaxies:
\begin{equation}
    P_{\rm shot} = \left(\frac{\lambda_{\rm rest}}{4\pi H(z)}\right)^2\int dM_{\rm h}\frac{dn}{dM_{\rm h}} L_{\rm sp}^2(M_{\rm h}, z)
\end{equation}
and clustering component reflects that spatial distribution of galaxies is linked to the dark matter distribution: 
\begin{equation}
    P_{\rm clust} = \overline{b}^2 I_{\rm mean}^2 P_{\delta\delta}.
\end{equation}
Here $I_{\rm mean}$ is an average intensity, calculated from Eq.~\eqref{eq:mean_intensity}, $\overline{b}^2$ is an average halo bias:
\begin{equation}
    \overline{b} = \frac{\int dM_{\rm h}\frac{dn}{dM_{\rm h}}L_{\rm sp}(M_{\rm h}, z)b(M_{\rm h}, z)}{\int dM_{\rm h}\frac{dn}{dM_{\rm h}}L_{\rm sp}(M_{\rm h}, z)}
\end{equation}
and $P_{\delta\delta}$ is matter power density.
In the Fig.~\ref{fig:power_spectrum_err} we show example of  power spectrum prediction for \CII\, and HD emission in our model, where $k$ is a wavenumber after Fourier transform.

\subsection{Errors on power spectrum}

\begin{figure*}
\begin{minipage}{0.49\textwidth}
\centering
\includegraphics[width=\textwidth]{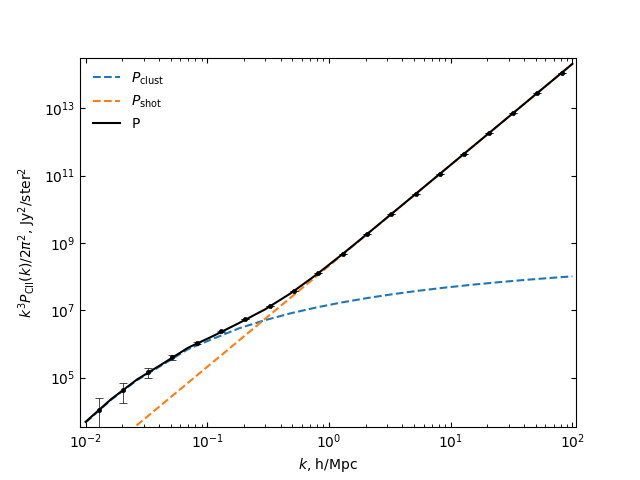}
\end{minipage}
\hfill 
\begin{minipage}{0.49\textwidth}
\centering
\includegraphics[width=\textwidth]{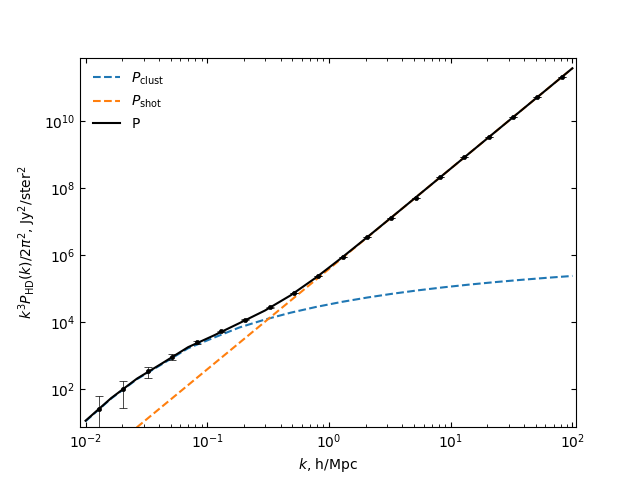}
\end{minipage}
\caption{Power spectrum for \CII\, (left panel) and HD (right panel) line emission for galaxies at $z = 3$. Here dashed curves show clustering (orange) and shot noise (blue) components, solid black curves show total power spectrum. Errors are calculated for CONCERTO survey parameters. }
\label{fig:power_spectrum_err}
\end{figure*}

Let us assume a telescope observing in angular size $\Omega_{\rm survey}$ in total bandwidth $B_{\nu}$. Detector consists of $N_{\rm spec}$ spectrometers. Angular size of each beam is $\Omega_{\rm beam}$, spectral bin is $\delta\nu$.

Error on the power spectrum measurements:
\begin{equation}
    \Delta P = \frac{P_{\rm N} + P}{\sqrt{N_{\rm m}}},
\end{equation}
where $P_{\rm N}$ is a noise power spectrum. Following \citealt{Gong2012, Dumitru2019}:
\begin{equation}
    P_{\rm N} = V_{\rm pix}\frac{\sigma_{\rm pix}^2}{t_{\rm pix}^{\rm obs}} = V_{\rm pix}\frac{{\rm NEI}^2}{N_{\rm spec}\left(\frac{\Omega_{\rm beam}}{\Omega_{\rm survey}}\right)t_{\rm obs}}.
\end{equation}

$V_{\rm pix} = D_{\rm C}^2 y \Omega_{\rm beam}\delta\nu$ is a volume observed by a single pixel or voxel, $y = \lambda_{\rm rest}(1 + z)^2 / H(z)$, NEI is noise equivalent intensity. Here $D_{\rm C}$ is a comoving distance, $H(z)$ is Hubble parameter. 

The number of modes in $k$ is 
\begin{equation}
    N_{m} = 2\pi k^2\Delta k \frac{V_{\rm survey}}{(2\pi)^3},
\end{equation}

where $V_{\rm survey}$ is the volume observed by survey: $V_S = D_{\rm C}^2y\Omega_{\rm survey}B_{\nu}$, $\Delta k$ is the size of the bin in Fourier space. Estimation on power spectrum errors $\Delta P$ for CONCERTO survey \citep[][]{Dumitru2019} are shown in the Fig.~\ref{fig:power_spectrum_err}.

\section{Discussion}
\label{sect:discussion}

Our presented semi-analytical approach offers a computationally efficient alternative to full hydrodynamic simulations \citep[e.g.][]{Kannan2020, Deng2024} while still capturing the key physics of CNM/WNM phase separation, chemistry and excitation of species presented in the model. Unlike empirical scaling relations \citep{Blitz2006}, our model connects emission directly to local physical conditions (metallicity, UV field, CRIR, pressure), allowing predictions for low-metallicity, high-redshift galaxies that dominate the LIM signal. We also separated thermal pressure and total pressure in galaxies, which more correctly describes thermal state of ISM. We found that our predicted total galactic \CII\ luminosity (see Fig.~\ref{fig:total_luminosity}) lies between the estimates of \citealt{Vallini2015} and \citealt{Padmanabhan2019}, with a steeper faint end slope due to enhanced \CII\ excitation in low metallicity CNM. This is a key prediction that can be tested with future LIM surveys. 

One can note, that our current model does not take into account emission from photodissociation regions (PDRs, for review see \citealt{Hollenbach1999}) may contribute significantly to the total \CII\ and probably HD budget in star-forming galaxies 
\citep[][]{Stacey1991,Madden1993,Croxall2017, Wright1999}, especially at cosmic noon $(z\sim2-3)$ and reionization epochs $(z\sim5-7)$. These PDRs are arisen between molecular clouds and ionized gas, where far-UV photons $(6\,{\rm eV} < h\nu < 13.6\,{\rm eV})$ dominate the heating and chemistry.  In PDRs, \CII\ is produced by UV photoionization of neutral carbon \CI\ and is efficiently excited via collisions with H$_2$, H, and electrons at the high densities $(n\sim10^{3}-10^{5} \rm cm^{-3})$ and moderate temperatures $(T\sim 100-1000\,\rm K)$. These conditions are not captured by our two-phase (CNM/WNM) equilibrium model, which is designed for the diffuse ISM. The slope at low masses (Fig.~\ref{fig:total_luminosity}) is probably dominated by diffuse CNM in low mass, low SFR galaxies, where PDRs are less prominent. Thus, our prediction for faint galaxies may be reliable, while bright-end of the galaxy distribution can be underestimated. This may have direct consequences for the power spectrum calculations. Indeed, PDRs are more clustered within star-forming regions. Adding them would increase the clustering component of the \CII\ and HD power spectrum  on small scales $(k\gtrsim0.5\,\rm Mpc^{-1})$ and potentially reduce the shot-noise term if PDR emission correlates with the halo mass more steeply. Future LIM surveys such as CONCERTO, TIME, and CCAT-p will detect CII from both diffuse CNM and compact PDRs \citep{VanCuyck2023,Sun2021,Stacey2018}. Ignoring PDRs could lead to biased interpretations of the mean intensity and power spectrum amplitude.

Our results show that HD 112\,$\mu$m emission is significantly fainter than \CII\,157\,$\mu$m for most galaxy masses (Fig.~\ref{fig:total_luminosity}, right panel). However, HD becomes relatively more important in low-metallicity, high-redshift galaxies due to enhanced HD/H$_2$ abundance \citep{Balashev2020}. While HD is most likely undetectable in individual galaxies with current instruments as ALMA, its cumulative signal in LIM could be measurable in deep surveys (e.g., CONCERTO). The HD power spectrum (Fig.~\ref{fig:power_spectrum_err}, right panel) has a higher shot-noise contribution relative to clustering compared to \CII, because HD emission originates from more compact, CNM-dominated regions. This makes HD a potential probe of a small-scale structure of the cold gas in faint galaxies. We emphasize that stacking of multiple redshift bins or cross-correlating \CII\ and HD maps could improve the signal-to-noise ratio, as the two lines trace related but distinct gas phases.

In addition to mentioned above contribution of emission from PDRs, we note that there are several simplification of presented model, that should be address in the future work. First of all, while we model the distribution of the thermal pressures, emulating the real clumpy ISM, we did not take into account possible global structures as spiral arms, while statistically these can be averaged. 
{  Additionally, we did not consider a} possibility that \CII\ line can be optically thick, especially for the high inclined disks\footnote{CII\,157\,$\mu$m can become moderately thick at high column densities, $N({\rm H}) \gtrsim 10^{22}\,\rm cm^{-2}$.}. This will evidently suppress the observed intensity. Some subtle physical effect in the ISM should also be taken into account, e.g. UV pumping of HD and CII levels, that may contribute up to $\sim20$ percents  in unshielded outer regions and/or under the strong radiation field. Also we scaled the cosmic ray ionization rate directly to the SFR/UV field, while in reality, CR transport may decouple these parameters at low metallicities. Additionally, the values of the fiducial parameters (e.g. the thermal pressure scaling distribution) can be adjusted and/or argued more quantitatively.

\section{Conclusions}
\label{sect:conclusions}

In this paper we present a semi-analytical model which allows to study properties of neutral ISM in a galaxy with arbitrary halo mass $M_{\rm h}$ at redshift $z$. Halo mass sets the profiles of physical parameters in a galaxy and a
novel approach for separation of cold and warm neutral medium, 
which defines thermal balance and excitation of species in the medium. This approach depends on the physical parameters, defined by the distance from the galaxy center. Using halo mass function we sample a population of galaxies at redshift $z$. Our model allows to get quick results and not depends on the results of large time-consuming cosmological simulations.
The main results of the current work are:

(i) we used proposed sampling of galaxies and calculated \HI\, and H$_2$ column densities to constrain distribution functions of $N({\rm HI})$ and $N({\rm H_2})$ found in absorption at random position in the sampled galaxy at high redshifts;

(ii) our model allows to calculate line emission of various species and to find surface brightness and total luminosity of these species in galaxy with halo mass $M_{\rm h}$ at redshift $z$. In this paper we focus on the HD and \CII\, emission, but our model can be subsequently expanded on other elements, such as \CI\, or \OI;

(iii) our model can be used to estimate \CII\, luminosity function at a wide range of redshifts and we show our constraints for luminosity function for the redshift range from 3 to 7;

(iv) we applied our model to make predictions of \CII\, and HD power spectra for future intensity mapping experiments.

In summary, our model bridges the gap between detailed ISM physics and large-scale galaxy statistics, providing realistic predictions for \CII\ and HD LIM. While HD LIM is challenging, it offers a unique window into the cold, deuterium-enriched gas in faint, high-redshift galaxies. Nevertheless, our model can be extended to \CI\ and \OI\ far-infrared lines, which also trace CNM and may provide additional LIM channels. One of the main advantages of the presented model is that it is computationally efficient alternative to full hydrodynamic simulations, and hence it can be readily used in machine-learning emulators to rapidly explore parameter space for upcoming LIM experiments (e.g., CONCERTO, TIME, CCAT-p, COMAP).

Besides this, the phase separation formalism that we developed in this work seems to be powerful enough to {  be} directly applied to various tasks, e.g. it can be used to match the 21cm absorption observations with optical \HI\ measurements in DLAs, or to match other absorption statistics, especially connected with CNM. Another important point is that it can be  coupled with kinematical modeling, either within selected halo, or in between of them, to be able to match the proximate absorption line statistics started to appear recently.

\section*{Acknowledgments}

This work was supported by Theoretical Physics and Mathematics Advancement Foundation “BASIS”. We thank an anonymous referee for useful comments and suggestions. 

\section*{Data Availability}

The derived data produced in this paper can be shared on
reasonable request to the corresponding author.


\bibliographystyle{mnras}
\bibliography{references.bib}

\begin{thebibliography}{}
\makeatletter
\relax
\def\mn@urlcharsother{\let\do\@makeother \do\$\do\&\do\#\do\^\do\_\do\%\do\~}
\def\mn@doi{\begingroup\mn@urlcharsother \@ifnextchar [ {\mn@doi@}
  {\mn@doi@[]}}
\def\mn@doi@[#1]#2{\def\@tempa{#1}\ifx\@tempa\@empty \href
  {http://dx.doi.org/#2} {doi:#2}\else \href {http://dx.doi.org/#2} {#1}\fi
  \endgroup}
\def\mn@eprint#1#2{\mn@eprint@#1:#2::\@nil}
\def\mn@eprint@arXiv#1{\href {http://arxiv.org/abs/#1} {{\tt arXiv:#1}}}
\def\mn@eprint@dblp#1{\href {http://dblp.uni-trier.de/rec/bibtex/#1.xml}
  {dblp:#1}}
\def\mn@eprint@#1:#2:#3:#4\@nil{\def\@tempa {#1}\def\@tempb {#2}\def\@tempc
  {#3}\ifx \@tempc \@empty \let \@tempc \@tempb \let \@tempb \@tempa \fi \ifx
  \@tempb \@empty \def\@tempb {arXiv}\fi \@ifundefined
  {mn@eprint@\@tempb}{\@tempb:\@tempc}{\expandafter \expandafter \csname
  mn@eprint@\@tempb\endcsname \expandafter{\@tempc}}}

\bibitem[\protect\citeauthoryear{{Aravena} et~al.,}{{Aravena}
  et~al.}{2016}]{Aravena2016}
{Aravena} M.,  et~al., 2016, \mn@doi [\apj] {10.3847/1538-4357/833/1/71}, \href
  {https://ui.adsabs.harvard.edu/abs/2016ApJ...833...71A} {833, 71}

\bibitem[\protect\citeauthoryear{{Asplund}, {Grevesse}, {Sauval}  \&
  {Scott}}{{Asplund} et~al.}{2009}]{Asplund2009}
{Asplund} M.,  {Grevesse} N.,  {Sauval} A.~J.,   {Scott} P.,  2009, \mn@doi
  [\araa] {10.1146/annurev.astro.46.060407.145222}, \href
  {https://ui.adsabs.harvard.edu/abs/2009ARA&A..47..481A} {47, 481}

\bibitem[\protect\citeauthoryear{{Balashev} \& {Kosenko}}{{Balashev} \&
  {Kosenko}}{2020}]{Balashev2020}
{Balashev} S.~A.,  {Kosenko} D.~N.,  2020, \mn@doi [\mnras]
  {10.1093/mnrasl/slz180}, \href
  {https://ui.adsabs.harvard.edu/abs/2020MNRAS.492L..45B} {492, L45}

\bibitem[\protect\citeauthoryear{{Balashev} \& {Kosenko}}{{Balashev} \&
  {Kosenko}}{2024}]{Balashev2024}
{Balashev} S.~A.,  {Kosenko} D.~N.,  2024, \mn@doi [\mnras]
  {10.1093/mnras/stad3971}, \href
  {https://ui.adsabs.harvard.edu/abs/2024MNRAS.52712109B} {527, 12109}

\bibitem[\protect\citeauthoryear{{Balashev} \& {Noterdaeme}}{{Balashev} \&
  {Noterdaeme}}{2018}]{Balashev2018}
{Balashev} S.~A.,  {Noterdaeme} P.,  2018, \mn@doi [\mnras]
  {10.1093/mnrasl/sly067}, \href
  {https://ui.adsabs.harvard.edu/abs/2018MNRAS.478L...7B} {478, L7}

\bibitem[\protect\citeauthoryear{{Balashev} et~al.,}{{Balashev}
  et~al.}{2019}]{Balashev2019}
{Balashev} S.~A.,  et~al., 2019, \mn@doi [\mnras] {10.1093/mnras/stz2707},
  \href {https://ui.adsabs.harvard.edu/abs/2019MNRAS.490.2668B} {490, 2668}

\bibitem[\protect\citeauthoryear{{Balashev}, {Telikova}  \&
  {Noterdaeme}}{{Balashev} et~al.}{2022}]{Balashev2022}
{Balashev} S.~A.,  {Telikova} K.~N.,   {Noterdaeme} P.,  2022, \mn@doi [\mnras]
  {10.1093/mnrasl/slab119}, \href
  {https://ui.adsabs.harvard.edu/abs/2022MNRAS.509L..26B} {509, L26}

\bibitem[\protect\citeauthoryear{{Barinovs}, {van Hemert}, {Krems}  \&
  {Dalgarno}}{{Barinovs} et~al.}{2005}]{Barinovs2005}
{Barinovs} {\u{G}}.,  {van Hemert} M.~C.,  {Krems} R.,   {Dalgarno} A.,  2005,
  \mn@doi [\apj] {10.1086/426860}, \href
  {https://ui.adsabs.harvard.edu/abs/2005ApJ...620..537B} {620, 537}

\bibitem[\protect\citeauthoryear{{Behroozi}, {Wechsler}, {Hearin}  \&
  {Conroy}}{{Behroozi} et~al.}{2019}]{Behroozi2019}
{Behroozi} P.,  {Wechsler} R.~H.,  {Hearin} A.~P.,   {Conroy} C.,  2019,
  \mn@doi [\mnras] {10.1093/mnras/stz1182}, \href
  {https://scixplorer.org/abs/2019MNRAS.488.3143B} {488, 3143}

\bibitem[\protect\citeauthoryear{{Belfiore} et~al.,}{{Belfiore}
  et~al.}{2017}]{Belfiore2017}
{Belfiore} F.,  et~al., 2017, \mn@doi [\mnras] {10.1093/mnras/stx789}, \href
  {https://scixplorer.org/abs/2017MNRAS.469..151B} {469, 151}

\bibitem[\protect\citeauthoryear{{Bergin} et~al.,}{{Bergin}
  et~al.}{2013}]{Bergin2013}
{Bergin} E.~A.,  et~al., 2013, \mn@doi [\nat] {10.1038/nature11805}, \href
  {https://ui.adsabs.harvard.edu/abs/2013Natur.493..644B} {493, 644}

\bibitem[\protect\citeauthoryear{{Bialy} \& {Sternberg}}{{Bialy} \&
  {Sternberg}}{2016}]{Bialy2016}
{Bialy} S.,  {Sternberg} A.,  2016, \mn@doi [\apj]
  {10.3847/0004-637X/822/2/83}, \href
  {https://ui.adsabs.harvard.edu/abs/2016ApJ...822...83B} {822, 83}

\bibitem[\protect\citeauthoryear{{Bialy} \& {Sternberg}}{{Bialy} \&
  {Sternberg}}{2019}]{Bialy2019}
{Bialy} S.,  {Sternberg} A.,  2019, \mn@doi [\apj] {10.3847/1538-4357/ab2fd1},
  \href {https://ui.adsabs.harvard.edu/abs/2019ApJ...881..160B} {881, 160}

\bibitem[\protect\citeauthoryear{{Bialy} et~al.,}{{Bialy}
  et~al.}{2026}]{Bialy2026}
{Bialy} S.,  et~al., 2026, \mn@doi [Nature Astronomy]
  {10.1038/s41550-025-02771-9}, \href
  {https://ui.adsabs.harvard.edu/abs/2026NatAs..10..540B} {10, 540}

\bibitem[\protect\citeauthoryear{{Blitz} \& {Rosolowsky}}{{Blitz} \&
  {Rosolowsky}}{2006}]{Blitz2006}
{Blitz} L.,  {Rosolowsky} E.,  2006, \mn@doi [\apj] {10.1086/505417}, \href
  {https://ui.adsabs.harvard.edu/abs/2006ApJ...650..933B} {650, 933}

\bibitem[\protect\citeauthoryear{{Bouwens} et~al.,}{{Bouwens}
  et~al.}{2015}]{Bouwens2015}
{Bouwens} R.~J.,  et~al., 2015, \mn@doi [\apj] {10.1088/0004-637X/803/1/34},
  \href {https://ui.adsabs.harvard.edu/abs/2015ApJ...803...34B} {803, 34}

\bibitem[\protect\citeauthoryear{{Bradford}, {Geha}, {Greene}, {Reines}  \&
  {Dickey}}{{Bradford} et~al.}{2018}]{Bradford2018}
{Bradford} J.~D.,  {Geha} M.~C.,  {Greene} J.~E.,  {Reines} A.~E.,   {Dickey}
  C.~M.,  2018, \mn@doi [\apj] {10.3847/1538-4357/aac88d}, \href
  {https://scixplorer.org/abs/2018ApJ...861...50B} {861, 50}

\bibitem[\protect\citeauthoryear{{Breysse}, {Foreman}, {Keating}, {Meyers}  \&
  {Murray}}{{Breysse} et~al.}{2022}]{Breysse2022}
{Breysse} P.~C.,  {Foreman} S.,  {Keating} L.~C.,  {Meyers} J.,   {Murray} N.,
  2022, \mn@doi [\prd] {10.1103/PhysRevD.105.083009}, \href
  {https://ui.adsabs.harvard.edu/abs/2022PhRvD.105h3009B} {105, 083009}

\bibitem[\protect\citeauthoryear{{Bryan} \& {Norman}}{{Bryan} \&
  {Norman}}{1998}]{Bryan1998}
{Bryan} G.~L.,  {Norman} M.~L.,  1998, \mn@doi [\apj] {10.1086/305262}, \href
  {https://scixplorer.org/abs/1998ApJ...495...80B} {495, 80}

\bibitem[\protect\citeauthoryear{{Croxall}, {van Zee}, {Lee}, {Skillman},
  {Lee}, {C{\^o}t{\'e}}, {Kennicutt}  \& {Miller}}{{Croxall}
  et~al.}{2009}]{Croxall2009}
{Croxall} K.~V.,  {van Zee} L.,  {Lee} H.,  {Skillman} E.~D.,  {Lee} J.~C.,
  {C{\^o}t{\'e}} S.,  {Kennicutt} Jr. R.~C.,   {Miller} B.~W.,  2009, \mn@doi
  [\apj] {10.1088/0004-637X/705/1/723}, \href
  {https://scixplorer.org/abs/2009ApJ...705..723C} {705, 723}

\bibitem[\protect\citeauthoryear{{Croxall} et~al.,}{{Croxall}
  et~al.}{2017}]{Croxall2017}
{Croxall} K.~V.,  et~al., 2017, \mn@doi [\apj] {10.3847/1538-4357/aa8035},
  \href {https://ui.adsabs.harvard.edu/abs/2017ApJ...845...96C} {845, 96}

\bibitem[\protect\citeauthoryear{{Curti} et~al.,}{{Curti}
  et~al.}{2020}]{Curti2020b}
{Curti} M.,  et~al., 2020, \mn@doi [\mnras] {10.1093/mnras/stz3379}, \href
  {https://scixplorer.org/abs/2020MNRAS.492..821C} {492, 821}

\bibitem[\protect\citeauthoryear{{Deng}, {Li}, {Liu}, {Kannan}, {Smith}  \&
  {Bryan}}{{Deng} et~al.}{2024}]{Deng2024}
{Deng} Y.,  {Li} H.,  {Liu} B.,  {Kannan} R.,  {Smith} A.,   {Bryan} G.~L.,
  2024, \mn@doi [\aap] {10.1051/0004-6361/202450699}, \href
  {https://ui.adsabs.harvard.edu/abs/2024A&A...691A.231D} {691, A231}

\bibitem[\protect\citeauthoryear{{Dumitru}, {Kulkarni}, {Lagache}  \&
  {Haehnelt}}{{Dumitru} et~al.}{2019}]{Dumitru2019}
{Dumitru} S.,  {Kulkarni} G.,  {Lagache} G.,   {Haehnelt} M.~G.,  2019, \mn@doi
  [\mnras] {10.1093/mnras/stz617}, \href
  {https://ui.adsabs.harvard.edu/abs/2019MNRAS.485.3486D} {485, 3486}

\bibitem[\protect\citeauthoryear{{Foster}, {Keenan}  \& {Reid}}{{Foster}
  et~al.}{1996}]{Foster1996}
{Foster} V.~J.,  {Keenan} F.~P.,   {Reid} R.~H.~G.,  1996, \aap, \href
  {https://ui.adsabs.harvard.edu/abs/1996A&A...308.1009F} {308, 1009}

\bibitem[\protect\citeauthoryear{{Fynbo}, {Prochaska}, {Sommer-Larsen},
  {Dessauges-Zavadsky}  \& {M{\o}ller}}{{Fynbo} et~al.}{2008}]{Fynbo2008}
{Fynbo} J. P.~U.,  {Prochaska} J.~X.,  {Sommer-Larsen} J.,
  {Dessauges-Zavadsky} M.,   {M{\o}ller} P.,  2008, \mn@doi [\apj]
  {10.1086/589555}, \href
  {https://ui.adsabs.harvard.edu/abs/2008ApJ...683..321F} {683, 321}

\bibitem[\protect\citeauthoryear{{Gong}, {Cooray}, {Silva}, {Santos}, {Bock},
  {Bradford}  \& {Zemcov}}{{Gong} et~al.}{2012}]{Gong2012}
{Gong} Y.,  {Cooray} A.,  {Silva} M.,  {Santos} M.~G.,  {Bock} J.,  {Bradford}
  C.~M.,   {Zemcov} M.,  2012, \mn@doi [\apj] {10.1088/0004-637X/745/1/49},
  \href {https://ui.adsabs.harvard.edu/abs/2012ApJ...745...49G} {745, 49}

\bibitem[\protect\citeauthoryear{{Gratier} et~al.,}{{Gratier}
  et~al.}{2010}]{Gratier2010}
{Gratier} P.,  et~al., 2010, \mn@doi [\aap] {10.1051/0004-6361/201014441},
  \href {https://ui.adsabs.harvard.edu/abs/2010A&A...522A...3G} {522, A3}

\bibitem[\protect\citeauthoryear{{Hollenbach} \& {Tielens}}{{Hollenbach} \&
  {Tielens}}{1999}]{Hollenbach1999}
{Hollenbach} D.~J.,  {Tielens} A.~G.~G.~M.,  1999, \mn@doi [Reviews of Modern
  Physics] {10.1103/RevModPhys.71.173}, \href
  {https://ui.adsabs.harvard.edu/abs/1999RvMP...71..173H} {71, 173}

\bibitem[\protect\citeauthoryear{{Huang} et~al.,}{{Huang}
  et~al.}{2017}]{Huang2017}
{Huang} K.-H.,  et~al., 2017, \mn@doi [\apj] {10.3847/1538-4357/aa62a6}, \href
  {https://scixplorer.org/abs/2017ApJ...838....6H} {838, 6}

\bibitem[\protect\citeauthoryear{{Jones}, {Maiolino}, {Caselli}  \&
  {Carniani}}{{Jones} et~al.}{2020}]{Jones2020}
{Jones} G.~C.,  {Maiolino} R.,  {Caselli} P.,   {Carniani} S.,  2020, \mn@doi
  [\mnras] {10.1093/mnras/staa2689}, \href
  {https://ui.adsabs.harvard.edu/abs/2020MNRAS.498.4109J} {498, 4109}

\bibitem[\protect\citeauthoryear{{Kannan}, {Marinacci}, {Vogelsberger},
  {Sales}, {Torrey}, {Springel}  \& {Hernquist}}{{Kannan}
  et~al.}{2020}]{Kannan2020}
{Kannan} R.,  {Marinacci} F.,  {Vogelsberger} M.,  {Sales} L.~V.,  {Torrey} P.,
   {Springel} V.,   {Hernquist} L.,  2020, \mn@doi [\mnras]
  {10.1093/mnras/staa3249}, \href
  {https://ui.adsabs.harvard.edu/abs/2020MNRAS.499.5732K} {499, 5732}

\bibitem[\protect\citeauthoryear{{Khersonskii} \& {Varshalovich}}{{Khersonskii}
  \& {Varshalovich}}{1977}]{Khersonskii1977}
{Khersonskii} V.~K.,  {Varshalovich} D.~A.,  1977, Soviet Astronomy Letters,
  \href {https://ui.adsabs.harvard.edu/abs/1977SvAL....3..277K} {3, 277}

\bibitem[\protect\citeauthoryear{{K{\l}os}, {Dagdigian}, {Alexander}, {Faure}
  \& {Lique}}{{K{\l}os} et~al.}{2020}]{Klos2020}
{K{\l}os} J.,  {Dagdigian} P.~J.,  {Alexander} M.~H.,  {Faure} A.,   {Lique}
  F.,  2020, \mn@doi [\mnras] {10.1093/mnras/staa530}, \href
  {https://ui.adsabs.harvard.edu/abs/2020MNRAS.493.3491K} {493, 3491}

\bibitem[\protect\citeauthoryear{{Kosenko} \& {Balashev}}{{Kosenko} \&
  {Balashev}}{2023}]{Kosenko2023}
{Kosenko} D.~N.,  {Balashev} S.~A.,  2023, \mn@doi [\mnras]
  {10.1093/mnras/stad2299}, \href
  {https://ui.adsabs.harvard.edu/abs/2023MNRAS.525.2820K} {525, 2820}

\bibitem[\protect\citeauthoryear{{Kosenko}, {Balashev}, {Noterdaeme},
  {Krogager}, {Srianand}  \& {Ledoux}}{{Kosenko} et~al.}{2021}]{Kosenko2021}
{Kosenko} D.~N.,  {Balashev} S.~A.,  {Noterdaeme} P.,  {Krogager} J.~K.,
  {Srianand} R.,   {Ledoux} C.,  2021, \mn@doi [\mnras]
  {10.1093/mnras/stab1535}, \href
  {https://ui.adsabs.harvard.edu/abs/2021MNRAS.505.3810K} {505, 3810}

\bibitem[\protect\citeauthoryear{{Kovetz} et~al.,}{{Kovetz}
  et~al.}{2017}]{Kovetz2017}
{Kovetz} E.~D.,  et~al., 2017, \mn@doi [arXiv e-prints]
  {10.48550/arXiv.1709.09066}, \href
  {https://ui.adsabs.harvard.edu/abs/2017arXiv170909066K} {p. arXiv:1709.09066}

\bibitem[\protect\citeauthoryear{{Krogager} \& {Noterdaeme}}{{Krogager} \&
  {Noterdaeme}}{2020}]{Krogager2020}
{Krogager} J.-K.,  {Noterdaeme} P.,  2020, \mn@doi [\aap]
  {10.1051/0004-6361/202039843}, \href
  {https://ui.adsabs.harvard.edu/abs/2020A&A...644L...6K} {644, L6}

\bibitem[\protect\citeauthoryear{{Krogager}, {Fynbo}, {M{\o}ller},
  {Noterdaeme}, {Heintz}  \& {Pettini}}{{Krogager} et~al.}{2019}]{Krogager2019}
{Krogager} J.-K.,  {Fynbo} J. P.~U.,  {M{\o}ller} P.,  {Noterdaeme} P.,
  {Heintz} K.~E.,   {Pettini} M.,  2019, \mn@doi [\mnras]
  {10.1093/mnras/stz1120}, \href
  {https://ui.adsabs.harvard.edu/abs/2019MNRAS.486.4377K} {486, 4377}

\bibitem[\protect\citeauthoryear{{Krogager}, {M{\o}ller}, {Christensen},
  {Noterdaeme}, {Fynbo}  \& {Freudling}}{{Krogager}
  et~al.}{2020}]{Krogager2020b}
{Krogager} J.-K.,  {M{\o}ller} P.,  {Christensen} L.~B.,  {Noterdaeme} P.,
  {Fynbo} J. P.~U.,   {Freudling} W.,  2020, \mn@doi [\mnras]
  {10.1093/mnras/staa1414}, \href
  {https://ui.adsabs.harvard.edu/abs/2020MNRAS.495.3014K} {495, 3014}

\bibitem[\protect\citeauthoryear{{Lagache}, {Cousin}  \& {Chatzikos}}{{Lagache}
  et~al.}{2018}]{Lagache2018}
{Lagache} G.,  {Cousin} M.,   {Chatzikos} M.,  2018, \mn@doi [\aap]
  {10.1051/0004-6361/201732019}, \href
  {https://ui.adsabs.harvard.edu/abs/2018A&A...609A.130L} {609, A130}

\bibitem[\protect\citeauthoryear{{Lian} \& {Luo}}{{Lian} \&
  {Luo}}{2024}]{Lian2024}
{Lian} J.,  {Luo} L.,  2024, \mn@doi [\apjl] {10.3847/2041-8213/ad1492}, \href
  {https://scixplorer.org/abs/2024ApJ...960L..10L} {960, L10}

\bibitem[\protect\citeauthoryear{{Loiacono} et~al.,}{{Loiacono}
  et~al.}{2021}]{Loiacono2021}
{Loiacono} F.,  et~al., 2021, \mn@doi [\aap] {10.1051/0004-6361/202038607},
  \href {https://ui.adsabs.harvard.edu/abs/2021A&A...646A..76L} {646, A76}

\bibitem[\protect\citeauthoryear{Ma, Hopkins, Faucher-Giguère, Zolman,
  Muratov, Kereš  \& Quataert}{Ma et~al.}{2016}]{Ma2016}
Ma X.,  Hopkins P.~F.,  Faucher-Giguère C.-A.,  Zolman N.,  Muratov A.~L.,
  Kereš D.,   Quataert E.,  2016, \mn@doi [Monthly Notices of the Royal
  Astronomical Society] {10.1093/mnras/stv2659}, 456, 2140

\bibitem[\protect\citeauthoryear{{Madden}, {Geis}, {Genzel}, {Herrmann},
  {Jackson}, {Poglitsch}, {Stacey}  \& {Townes}}{{Madden}
  et~al.}{1993}]{Madden1993}
{Madden} S.~C.,  {Geis} N.,  {Genzel} R.,  {Herrmann} F.,  {Jackson} J.,
  {Poglitsch} A.,  {Stacey} G.~J.,   {Townes} C.~H.,  1993, \mn@doi [\apj]
  {10.1086/172539}, \href
  {https://ui.adsabs.harvard.edu/abs/1993ApJ...407..579M} {407, 579}

\bibitem[\protect\citeauthoryear{{Marcuzzo}, {Porciani}, {Romano-D{\'\i}az}  \&
  {Khatri}}{{Marcuzzo} et~al.}{2025}]{Marcuzzo2025}
{Marcuzzo} E.,  {Porciani} C.,  {Romano-D{\'\i}az} E.,   {Khatri} P.,  2025,
  \mn@doi [\aap] {10.1051/0004-6361/202554970}, \href
  {https://ui.adsabs.harvard.edu/abs/2025A&A...700A.211M} {700, A211}

\bibitem[\protect\citeauthoryear{{Noterdaeme}, {Ledoux}, {Petitjean}  \&
  {Srianand}}{{Noterdaeme} et~al.}{2008}]{Noterdaeme2008}
{Noterdaeme} P.,  {Ledoux} C.,  {Petitjean} P.,   {Srianand} R.,  2008, \mn@doi
  [\aap] {10.1051/0004-6361:20078780}, \href
  {https://ui.adsabs.harvard.edu/abs/2008A&A...481..327N} {481, 327}

\bibitem[\protect\citeauthoryear{{Noterdaeme} et~al.,}{{Noterdaeme}
  et~al.}{2012}]{Noterdaeme2012}
{Noterdaeme} P.,  et~al., 2012, \mn@doi [\aap] {10.1051/0004-6361/201220259},
  \href {https://ui.adsabs.harvard.edu/abs/2012A&A...547L...1N} {547, L1}

\bibitem[\protect\citeauthoryear{{Okamoto}, {Gao}  \& {Theuns}}{{Okamoto}
  et~al.}{2008}]{Okamoto2008}
{Okamoto} T.,  {Gao} L.,   {Theuns} T.,  2008, \mn@doi [\mnras]
  {10.1111/j.1365-2966.2008.13830.x}, \href
  {https://scixplorer.org/abs/2008MNRAS.390..920O} {390, 920}

\bibitem[\protect\citeauthoryear{{Olsen}, {Greve}, {Narayanan}, {Thompson},
  {Toft}  \& {Brinch}}{{Olsen} et~al.}{2015}]{Olsen2015}
{Olsen} K.~P.,  {Greve} T.~R.,  {Narayanan} D.,  {Thompson} R.,  {Toft} S.,
  {Brinch} C.,  2015, \mn@doi [\apj] {10.1088/0004-637X/814/1/76}, \href
  {https://ui.adsabs.harvard.edu/abs/2015ApJ...814...76O} {814, 76}

\bibitem[\protect\citeauthoryear{{Ostriker}, {McKee}  \& {Leroy}}{{Ostriker}
  et~al.}{2010}]{Ostriker2010}
{Ostriker} E.~C.,  {McKee} C.~F.,   {Leroy} A.~K.,  2010, \mn@doi [\apj]
  {10.1088/0004-637X/721/2/975}, \href
  {https://scixplorer.org/abs/2010ApJ...721..975O} {721, 975}

\bibitem[\protect\citeauthoryear{{Oxholm}}{{Oxholm}}{2022}]{Oxholm2022}
{Oxholm} T.~M.,  2022, \mn@doi [arXiv e-prints] {10.48550/arXiv.2204.00685},
  \href {https://ui.adsabs.harvard.edu/abs/2022arXiv220400685O} {p.
  arXiv:2204.00685}

\bibitem[\protect\citeauthoryear{{Padmanabhan}}{{Padmanabhan}}{2019}]{Padmanabhan2019}
{Padmanabhan} H.,  2019, \mn@doi [\mnras] {10.1093/mnras/stz1878}, \href
  {https://ui.adsabs.harvard.edu/abs/2019MNRAS.488.3014P} {488, 3014}

\bibitem[\protect\citeauthoryear{{Padmanabhan} \& {Refregier}}{{Padmanabhan} \&
  {Refregier}}{2017}]{Padmanabhan2017}
{Padmanabhan} H.,  {Refregier} A.,  2017, \mn@doi [\mnras]
  {10.1093/mnras/stw2706}, \href
  {https://scixplorer.org/abs/2017MNRAS.464.4008P} {464, 4008}

\bibitem[\protect\citeauthoryear{{Padovani} et~al.,}{{Padovani}
  et~al.}{2022}]{Padovani2022}
{Padovani} M.,  et~al., 2022, \mn@doi [\aap] {10.1051/0004-6361/202142560},
  \href {https://ui.adsabs.harvard.edu/abs/2022A&A...658A.189P} {658, A189}

\bibitem[\protect\citeauthoryear{{Pineda}, {Langer}  \& {Goldsmith}}{{Pineda}
  et~al.}{2014}]{Pineda2014}
{Pineda} J.~L.,  {Langer} W.~D.,   {Goldsmith} P.~F.,  2014, \mn@doi [\aap]
  {10.1051/0004-6361/201424054}, \href
  {https://ui.adsabs.harvard.edu/abs/2014A&A...570A.121P} {570, A121}

\bibitem[\protect\citeauthoryear{{Planck Collaboration} et~al.,}{{Planck
  Collaboration} et~al.}{2020}]{Planck2020}
{Planck Collaboration} et~al., 2020, \mn@doi [\aap]
  {10.1051/0004-6361/201833910}, \href
  {https://ui.adsabs.harvard.edu/abs/2020A&A...641A...6P} {641, A6}

\bibitem[\protect\citeauthoryear{{Popesso} et~al.,}{{Popesso}
  et~al.}{2023}]{Popesso2023}
{Popesso} P.,  et~al., 2023, \mn@doi [\mnras] {10.1093/mnras/stac3214}, \href
  {https://scixplorer.org/abs/2023MNRAS.519.1526P} {519, 1526}

\bibitem[\protect\citeauthoryear{{Puchwein}, {Haardt}, {Haehnelt}  \&
  {Madau}}{{Puchwein} et~al.}{2019}]{Puchwein2019}
{Puchwein} E.,  {Haardt} F.,  {Haehnelt} M.~G.,   {Madau} P.,  2019, \mn@doi
  [\mnras] {10.1093/mnras/stz222}, \href
  {https://scixplorer.org/abs/2019MNRAS.485...47P} {485, 47}

\bibitem[\protect\citeauthoryear{{R{\'e}my-Ruyer} et~al.,}{{R{\'e}my-Ruyer}
  et~al.}{2014}]{RemyRuyer2014}
{R{\'e}my-Ruyer} A.,  et~al., 2014, \mn@doi [\aap]
  {10.1051/0004-6361/201322803}, \href
  {https://ui.adsabs.harvard.edu/abs/2014A&A...563A..31R} {563, A31}

\bibitem[\protect\citeauthoryear{{Roychowdhury}, {Chengalur}, {Karachentsev}
  \& {Kaisina}}{{Roychowdhury} et~al.}{2013}]{Roychowdhury2013}
{Roychowdhury} S.,  {Chengalur} J.~N.,  {Karachentsev} I.~D.,   {Kaisina}
  E.~I.,  2013, \mn@doi [\mnras] {10.1093/mnrasl/slt123}, \href
  {https://scixplorer.org/abs/2013MNRAS.436L.104R} {436, L104}

\bibitem[\protect\citeauthoryear{{S{\'a}nchez-Janssen}
  et~al.,}{{S{\'a}nchez-Janssen} et~al.}{2019}]{SanchezJanssen2019}
{S{\'a}nchez-Janssen} R.,  et~al., 2019, \mn@doi [\mnras]
  {10.1093/mnrasl/slz008}, \href
  {https://scixplorer.org/abs/2019MNRAS.486L...1S} {486, L1}

\bibitem[\protect\citeauthoryear{{Savage} \& {Mathis}}{{Savage} \&
  {Mathis}}{1979}]{Savage1979}
{Savage} B.~D.,  {Mathis} J.~S.,  1979, \mn@doi [\araa]
  {10.1146/annurev.aa.17.090179.000445}, \href
  {https://ui.adsabs.harvard.edu/abs/1979ARA&A..17...73S} {17, 73}

\bibitem[\protect\citeauthoryear{{Schechter}}{{Schechter}}{1976}]{Schechter1976}
{Schechter} P.,  1976, \mn@doi [\apj] {10.1086/154079}, \href
  {https://ui.adsabs.harvard.edu/abs/1976ApJ...203..297S} {203, 297}

\bibitem[\protect\citeauthoryear{{Sheth}, {Mo}  \& {Tormen}}{{Sheth}
  et~al.}{2001}]{Sheth2001}
{Sheth} R.~K.,  {Mo} H.~J.,   {Tormen} G.,  2001, \mn@doi [\mnras]
  {10.1046/j.1365-8711.2001.04006.x}, \href
  {https://ui.adsabs.harvard.edu/abs/2001MNRAS.323....1S} {323, 1}

\bibitem[\protect\citeauthoryear{{Silva}, {Santos}, {Cooray}  \&
  {Gong}}{{Silva} et~al.}{2015}]{Silva2015}
{Silva} M.,  {Santos} M.~G.,  {Cooray} A.,   {Gong} Y.,  2015, \mn@doi [\apj]
  {10.1088/0004-637X/806/2/209}, \href
  {https://ui.adsabs.harvard.edu/abs/2015ApJ...806..209S} {806, 209}

\bibitem[\protect\citeauthoryear{{Somerville} et~al.,}{{Somerville}
  et~al.}{2018}]{Somerville2018}
{Somerville} R.~S.,  et~al., 2018, \mn@doi [\mnras] {10.1093/mnras/stx2040},
  \href {https://scixplorer.org/abs/2018MNRAS.473.2714S} {473, 2714}

\bibitem[\protect\citeauthoryear{{Stacey}, {Townes}, {Poglitsch}, {Madden},
  {Jackson}, {Herrmann}, {Genzel}  \& {Geis}}{{Stacey}
  et~al.}{1991}]{Stacey1991}
{Stacey} G.~J.,  {Townes} C.~H.,  {Poglitsch} A.,  {Madden} S.~C.,  {Jackson}
  J.~M.,  {Herrmann} F.,  {Genzel} R.,   {Geis} N.,  1991, \mn@doi [\apjl]
  {10.1086/186208}, \href
  {https://ui.adsabs.harvard.edu/abs/1991ApJ...382L..37S} {382, L37}

\bibitem[\protect\citeauthoryear{{Stacey} et~al.,}{{Stacey}
  et~al.}{2018}]{Stacey2018}
{Stacey} G.~J.,  et~al., 2018, in {Marshall} H.~K.,  {Spyromilio} J.,  eds,
  Society of Photo-Optical Instrumentation Engineers (SPIE) Conference Series
  Vol. 10700, Ground-based and Airborne Telescopes VII. p. 107001M (\mn@eprint
  {arXiv} {1807.04354}), \mn@doi{10.1117/12.2314031}

\bibitem[\protect\citeauthoryear{{Sun} et~al.,}{{Sun} et~al.}{2021}]{Sun2021}
{Sun} G.,  et~al., 2021, \mn@doi [\apj] {10.3847/1538-4357/abfe62}, \href
  {https://ui.adsabs.harvard.edu/abs/2021ApJ...915...33S} {915, 33}

\bibitem[\protect\citeauthoryear{{Tacconi} et~al.,}{{Tacconi}
  et~al.}{2018}]{Tacconi2018}
{Tacconi} L.~J.,  et~al., 2018, \mn@doi [\apj] {10.3847/1538-4357/aaa4b4},
  \href {https://scixplorer.org/abs/2018ApJ...853..179T} {853, 179}

\bibitem[\protect\citeauthoryear{{{\"U}bler} et~al.,}{{{\"U}bler}
  et~al.}{2019}]{Ubler2019}
{{\"U}bler} H.,  et~al., 2019, \mn@doi [\apj] {10.3847/1538-4357/ab27cc}, \href
  {https://scixplorer.org/abs/2019ApJ...880...48U} {880, 48}

\bibitem[\protect\citeauthoryear{{Vallini}, {Gallerani}, {Ferrara},
  {Pallottini}  \& {Yue}}{{Vallini} et~al.}{2015}]{Vallini2015}
{Vallini} L.,  {Gallerani} S.,  {Ferrara} A.,  {Pallottini} A.,   {Yue} B.,
  2015, \mn@doi [\apj] {10.1088/0004-637X/813/1/36}, \href
  {https://ui.adsabs.harvard.edu/abs/2015ApJ...813...36V} {813, 36}

\bibitem[\protect\citeauthoryear{{Van Cuyck} et~al.,}{{Van Cuyck}
  et~al.}{2023}]{VanCuyck2023}
{Van Cuyck} M.,  et~al., 2023, \mn@doi [\aap] {10.1051/0004-6361/202346270},
  \href {https://ui.adsabs.harvard.edu/abs/2023A&A...676A..62V} {676, A62}

\bibitem[\protect\citeauthoryear{{Wang} et~al.,}{{Wang}
  et~al.}{2024}]{Wang2024}
{Wang} F.,  et~al., 2024, \mn@doi [\apj] {10.3847/1538-4357/ad3fb4}, \href
  {https://ui.adsabs.harvard.edu/abs/2024ApJ...968....9W} {968, 9}

\bibitem[\protect\citeauthoryear{{Wilson} \& {Bell}}{{Wilson} \&
  {Bell}}{2002}]{Wilson2002}
{Wilson} N.~J.,  {Bell} K.~L.,  2002, \mn@doi [\mnras]
  {10.1046/j.1365-8711.2002.05982.x}, \href
  {https://ui.adsabs.harvard.edu/abs/2002MNRAS.337.1027W} {337, 1027}

\bibitem[\protect\citeauthoryear{{Wisnioski} et~al.,}{{Wisnioski}
  et~al.}{2015}]{Wisnioski2015}
{Wisnioski} E.,  et~al., 2015, \mn@doi [\apj] {10.1088/0004-637X/799/2/209},
  \href {https://scixplorer.org/abs/2015ApJ...799..209W} {799, 209}

\bibitem[\protect\citeauthoryear{{Wolfire}, {McKee}, {Hollenbach}  \&
  {Tielens}}{{Wolfire} et~al.}{2003}]{Wolfire2003}
{Wolfire} M.~G.,  {McKee} C.~F.,  {Hollenbach} D.,   {Tielens} A.~G.~G.~M.,
  2003, \mn@doi [\apj] {10.1086/368016}, \href
  {https://ui.adsabs.harvard.edu/abs/2003ApJ...587..278W} {587, 278}

\bibitem[\protect\citeauthoryear{{Wright}, {van Dishoeck}, {Cox}, {Sidher}  \&
  {Kessler}}{{Wright} et~al.}{1999}]{Wright1999}
{Wright} C.~M.,  {van Dishoeck} E.~F.,  {Cox} P.,  {Sidher} S.~D.,   {Kessler}
  M.~F.,  1999, \mn@doi [\apjl] {10.1086/311960}, \href
  {https://ui.adsabs.harvard.edu/abs/1999ApJ...515L..29W} {515, L29}

\bibitem[\protect\citeauthoryear{{Yan} et~al.,}{{Yan} et~al.}{2020}]{Yan2020}
{Yan} L.,  et~al., 2020, \mn@doi [\apj] {10.3847/1538-4357/abc41c}, \href
  {https://ui.adsabs.harvard.edu/abs/2020ApJ...905..147Y} {905, 147}

\bibitem[\protect\citeauthoryear{{Yue}, {Ferrara}, {Pallottini}, {Gallerani}
  \& {Vallini}}{{Yue} et~al.}{2015}]{Yue2015}
{Yue} B.,  {Ferrara} A.,  {Pallottini} A.,  {Gallerani} S.,   {Vallini} L.,
  2015, \mn@doi [\mnras] {10.1093/mnras/stv933}, \href
  {https://ui.adsabs.harvard.edu/abs/2015MNRAS.450.3829Y} {450, 3829}

\bibitem[\protect\citeauthoryear{{Zabel} et~al.,}{{Zabel}
  et~al.}{2022}]{Zabel2022}
{Zabel} N.,  et~al., 2022, \mn@doi [\apj] {10.3847/1538-4357/ac6e68}, \href
  {https://ui.adsabs.harvard.edu/abs/2022ApJ...933...10Z} {933, 10}

\makeatother
\end{thebibliography}

\begin{appendix}

\section{Sampling the column density distribution function}
\label{sec:col_den_distr}

The column density distribution function that is usually used in cosmological absorption line surveys is defined as a number of the absorption system, $d\mathcal{N}$, per column density, $dN$ and absorption distance, $dX$, i.e.
\begin{equation}
    f(N, X) = \frac{d\mathcal{N}}{dN dX}.
\end{equation}

The probability to cross the system can be obtained as $dl_{\rm p} n_a \sigma_a$, where $dl_{\rm p}$ an infinitesimal of the proper length, while $n_a$ and $\sigma_a$ are number densities and cross-section of the absorbers. Given the halo mass approach, the cross section depends on the halo mass, and hence we should integrate over the halo mass distribution, i.e.
\begin{equation}
    \mathbb{P}(N'>N) = dl_{\rm p} \int\limits_0^{\infty}\frac{dn}{dM_{\rm h}} d\sigma(N'>N| M_{\rm h}) dM_{\rm h}
\end{equation}
using the relation between the proper distance with an absorption length, $dl_{\rm p} = c H_0^{-1}(1+z)^{-3} dX$ we relate the column density distribution to the halo distribution function as
\begin{equation}
    f(N, X) =  \frac{c}{H_0} \int\limits_0^{\infty}\frac{dn}{dM_{\rm h}} \frac{d\sigma(N'>N| M_{\rm h})}{dN} dM_{\rm h}.
\end{equation}

To get column density distribution for \HI\ and H$_2$ we need to calculate $\frac{d\sigma(N'>N| M_{\rm h})}{dN}$ which in our formalism should take into account that at each radius of the galaxy we have distribution of the column densities (either \HI, or H$_2$) which is inherited from the thermal pressure distribution, i.e.
\begin{equation}
    \sigma(N'>N| M_{\rm h}) = \int\limits_{0}^{\infty} db 2\pi b V_{\rm sel}(b) \mathbb{P}(N'>N|b), 
\end{equation}
where $V_{\rm sel}(b)$ is a selection function (see Eq.~\eqref{eq:sel}, which can be set $\equiv1$ if one need unbiased calculation) and $\mathbb{P}(N'>N|b)$ is a probability to have the column density higher than $N$ at each radius $b$. This probability can be derived from the thermal pressure distribution, $f_{P_{\rm th}}$, once one will relate the thermal pressure with \HI, H$_2$ column densities using Equations~\eqref{eq:f_cnm}, \eqref{eq:N_H} and \eqref{eq:HIH2}. For example, for $\rm H_2$, the $N(\rm H_2)$ is increasing function of the $P_{\rm th}$ since $N({\rm H_2}) = N_{\rm CNM} f_{\rm H_2}$, where $N_{\rm CNM} = N_{\rm H}(b) f_{\rm CNM}$, where $f_{\rm CNM} = f_{\rm CNM}(P_{\rm th}| b)$ (see Eq.~\eqref{eq:f_cnm}) and $f_{\rm H_2} = f_{\rm H_2}(N_{\rm CNM}| b)$ can be found from Eq.~\eqref{eq:HIH2}. Therefore by finding the reciprocial function of $P_{\rm th}(N_{\rm H_2})$ one can write 
\begin{equation}
    \sigma(N'>N| M_{\rm h}) = \int\limits_{0}^{\infty} db\, 2\pi b V_{\rm sel}(b) \int\limits_{N}^{\infty} dN_{\rm H_2} f_{P_{\rm th}}(P_{\rm th}(N_{\rm H_2})) \frac{dP_{\rm th}}{dN_{\rm H 2}}, 
\end{equation}
or finally 
\begin{equation}
    f(N, X) =  \frac{c}{H_0} \int\limits_0^{\infty}dM_{\rm h}\frac{dn}{dM_{\rm h}} \int\limits_{0}^{\infty} db\, 2\pi b V_{\rm sel}(b) f_{P_{\rm th}}(P_{\rm th}(N)) \frac{dP_{\rm th}}{dN}.
\end{equation}

Since the integrals here are rather complex functions, include the solutions of the \HI/H$_2$ transition and thermal balance that determined $P_{\rm th}(N)$, one can sample the integral using interpolation of the precalculated galaxy profiles, which we actually did in Section~\ref{sec:match_abs} to get column density distributions. In that case, one can {  sample} of the $\mathcal{N}$ number of the halos from the halo distribution function and then for each halo sample $b$ (from geometrical distribution $2\pi b$) and at each $b$ the thermal pressure, $P_{\rm th}$ which defines both $N_{\rm H_2}$ and $N_{\rm HI}$. Then to obtain an estimate on the column density distribution function in the range $N>N_{\rm min}$ one can count for the number of systems, $\Delta\mathcal{N}$ per specified column density bin, $\Delta N$, i.e.
\begin{equation}
    f(N, X) = \frac{\Delta\mathcal{N}}{\Delta N \Delta X},
\end{equation}
which should be properly normalized using total absorption length distance $\Delta X$, obtained from 
\begin{equation}
    \Delta X = \frac{\mathcal{N}}{\frac{c}{H_0} \int\limits_0^{\infty}\frac{dn}{dM_{\rm h}} \sigma(N>N_{\rm min}| M_{\rm h}) dM_{\rm h}}.
\end{equation}

\end{appendix}

\end{document}